\documentclass[lettersize,journal]{IEEEtran}
\usepackage{amsmath,amsfonts}
\usepackage{algorithmic}
\usepackage{algorithm}
\usepackage{array}  
\usepackage{amssymb,bm} 
\usepackage{multirow}
\usepackage{booktabs}
\usepackage[caption=false,font=normalsize,labelfont=sf,textfont=sf]{subfig}
\usepackage{textcomp}
\usepackage{stfloats}
\usepackage{url}
\usepackage{balance}
\usepackage{verbatim}
\usepackage{graphicx}
\usepackage{cite}
\usepackage{hyperref}

\hypersetup{
	colorlinks=true,
	citecolor=blue,
	linkcolor=blue,
	urlcolor=blue
}

\begin{document}

\title{Exploiting Jamming Periodicity for Joint Suppression and Radar Target Recognition
}
\author{Mei Liu, Xunzhang Gao, Xiangfeng Qiu, Bingning Li, Yunfei Zhao, Zhen Liu
\thanks{This work has been supported by the National Postdoctoral Program for Innovative Talents under Grant GZC20262278, the Stable Support Research Project of the Key Laboratory of Automatic Target Recognition under Grant WDZC20275290212, and the Hunan Provincial Graduate Student Research Innovation Program under Grant CX20250020. (\textit{Corresponding author: Xunzhang Gao}.)}
\thanks{The authors are with the College of Electronic Science and Technology, National University of Defense Technology, Changsha 410073, China (e-mail: liumei\_1214@sina.com; gaoxunzhang@nudt.edu.cn; qxf1981993100@163.com; zhao\_yunfei@nudt.edu.cn).}}

\markboth{VOL.~XX, NO.~XX, 2026}%
{Liu \MakeLowercase{\textit{et al.}}: Periodicity-Prior-Guided Joint Learning for Anti-Jamming Radar Target Recognition}


\maketitle

\begin{abstract}
Interrupted sampling repeater jamming introduces
periodically distributed false responses that overlap with target
scattering features and degrade radar target recognition.
Therefore, effective anti-jamming recognition requires suppressing
structured jamming while preserving discriminative target
information. To this end, this article proposes a periodicityprior-
guided coordinated learning network (PeCoNet) for target
recognition under ISRJ. Specifically, time-delay embedding is
used to estimate the jamming period from a single mixed echo,
based on which a periodic-consistency score is constructed. The
score guides range-dependent weighting of the echo, which is then
processed by a complex mask separation network for residual
jamming suppression. To retain information potentially weakened
during ISRJ suppression, a spectral-gated bypass provides a
complementary view from the original observation. Then, these
two views are jointly modeled by a dual-view multi-scale fusion
head for feature extraction and target recognition. Finally, the
jamming suppression and target recognition tasks are jointly
optimized through a recognition-guided gradient alignment strategy
that mitigates potential conflicts between the two objectives.
Experiments on simulated and measured data demonstrate that
PeCoNet achieves better jamming suppression and target recognition
performance than state-of-the-art methods. Moreover, by
exploiting jamming periodicity, the proposed method maintains
reliable performance under measured jamming.
\end{abstract}


\section{INTRODUCTION}
\label{SectionI}
The wideband radar can acquire rich target scattering information and has therefore been widely applied to imaging and recognition tasks such as remote sensing, precision guidance and target surveillance \cite{10509866, 8307437}.
However, with the rapid development of the digital radio frequency memory (DRFM) \cite{berger2003digital}, the active jamming capability of electronic countermeasure (ECM) systems has been substantially enhanced, posing a severe threat to the target sensing and recognition abilities of wideband radar. Among these threats, interrupted sampling repeater jamming (ISRJ) has become a representative deception jamming mode against wideband radar \cite{qiu2024distributed, qiu2024constrained, 11082674}, owing to its short response delay and high coherence with radar signal. By exploiting a periodic interrupted sampling and repeating mechanism, ISRJ can produce multiple false peaks after coherent processing that intermingle with the scattering features of the  target, degrading inter-class feature separability and thereby reducing the target recognition performance \cite{qu2020jrnet, qiu2025transmit}. Consequently, achieving effective jamming-resilient target recognition has become a critical problem that urgently requires a solution in radar sensing systems.

Traditional jamming suppression methods are categorized as single-pulse and multi-pulse approaches. Multi-pulse methods achieve signal separation by exploiting the statistical correlation or structural differences in cross-pulse observations. In \cite{9915479} and \cite{11644863}, the authors utilize robust principal component analysis (RPCA) to decompose the signal by exploiting the difference between the low-rank and sparse properties of the jamming and target components. In \cite{6092278}, independent component analysis (ICA) is employed to achieve blind jamming separation by exploiting statistical characteristics of different signals. However, the performance of these methods generally relies on the stability of the cross-pulse structure and the identifiability of the signal components, and their separation capability may be restricted as the jamming characteristics vary rapidly.  Single-pulse methods mainly include jamming reconstruction methods based on parametric modeling and separation methods based on time-frequency analysis (TFA). Reconstruction-based methods \cite{zhou2018parameter, zhang2020anti, gong2014eccm} estimate the jamming parameters and subsequently eliminate the jamming components. However, the suppression accuracy of these methods is tied to the fidelity of parameter estimation. As for TFA-based methods \cite{zhou2019time, chen2019band, xiong2017efficient}, they exploit the time-frequency distribution difference between the target echo and the jamming signal to achieve jamming separation. Nevertheless, their separation quality is bounded by factors such as time-frequency resolution and window selection. 

In recent years, with the rapid development of deep learning techniques, neraul network-based methods have opened new avenues for signal separation in complex jamming environments \cite{11241050}. For example, some studies achieve jamming suppression by unrolling iterative optimization algorithms into deep networks \cite{10874189, 11286227}. Meanwhile, some researchers employ neural networks to directly learn the nonlinear separation mapping between the target and the jamming signal from time-domain signals or time-frequency representations \cite{rs14143445, shi2026cvlstm}. Moreover, plenty of studies have begun to incorporate physical structural information into network design \cite{10547283, 11663417}, indicating that exploiting signal structural priors can provide beneficial constraints for data-driven jamming suppression. Nevertheless, it remains challenging to extract stable features that distinguish target responses from jamming under varying conditions.
Moreover, most approaches treat jamming suppression independently of downstream target recognition, which may weaken target-discriminative features and affect recognition performance.

To realize jamming-resilient radar target recognition, researchers integrate the jamming suppression and target recognition tasks into a unified learning framework. To achieve robust target detection under complex jamming conditions, Zhang et al. \cite{zhang2021end, ZhangAdversarial} develops end-to-end anti-jamming target detectors based on neural networks. To improve the recognition robustness of low signal-to-noise ratios (SNR) low probability of intercept (LPI) radar signals, Wang et al. \cite{WANG2026106277} proposed an end-to-end cascaded framework that jointly optimizes time-frequency noise suppression and multi-scale attentive classification. To achieve robust recognition at low SNRs, several works have proposed joint denoising-and-recognition networks \cite{10101853,liuNoise2025, 11303031}.
In the area of anti-jamming target recognition, Sun et al. \cite{11536784} employs a point spread function to characterize  high-range resolution profile (HRRP) distortion induced by ISRJ and assisted target recognition through prior-guided feature interaction. Zhang et al. \cite{11536784} proposes a spatial target recognition method based on a temporal-spatial feature aggregation network (TSFA-Net), achieving robust target recognition under data corruption conditions. 
While joint learning offers a promising way to integrate jamming suppression and target recognition, the two tasks may impose different optimization requirements on shared parameters. Specifically, the suppression task tends to recover the target signal structure, whereas the recognition task focuses more on discriminative features. This discrepancy may produce conflicting parameter update directions \cite{10693501, 10979291}, thereby limiting the effectiveness of joint training.

To address these issues, this paper proposes a periodicity-prior-guided coordinated learning network (PeCoNet) that integrates jamming suppression and target recognition in an end-to-end framework through a gradient alignment strategy. Firstly, a periodic-consistency filter (PCF) is designed to estimate the jamming prior from a single-frame HRRP to achieve preliminary localization of potential jamming regions. A complex mask separation network (CMS-Net)  further separates the residual jamming from the target scattering response. Secondly, a spectral-gated bypass (SGB) is introduced to extract complementary information from the original observations. Then, the extracted feature is combined with the ISRJ-suppressed features and fed into a dual-view multi-scale fusion (DMF) module for discriminative information exploration and target recognition. Finally, a recognition-oriented gradient alignment (RGA) is designed to coordinate the gradient updates of the jamming suppression and target recognition tasks, thereby boosting the robustness of target recognition against active jamming. The contributions of this paper are as follows:
\begin{itemize}
	\item[(1)] A periodicity-prior-guided jamming suppression method is proposed. A periodic-consistency filter first estimates the repetition interval from a single jammed HRRP and maps the estimated periodic structure to a location-dependent jamming score. This score softly attenuates the dominant jamming, guiding the subsequent complex mask separation network to explicitly separate the residual jamming from the target component. By cascading structural prior guidance with data-driven refinement, this design achieves robust jamming suppression.
	\item[(2)] An anti-jamming target recognition method based on dual-view multi-scale feature fusion is proposed. Since jamming suppression may degrade target discriminative information, a spectral-gated bypass is introduced to extract complementary information from the original echo. Subsequently, a dual-view multi-scale fusion module is designed to integrate features from the jamming suppression branch and the spectral-gated bypass. By jointly modeling multi-scale features from both inputs, this module significantly enhances the target representation under complex jamming conditions.
	\item[(3)] A recognition-oriented gradient alignment mechanism is proposed. To resolve the gradient direction conflicts between signal reconstruction and recognition tasks, RGA treats recognition as the optimization priority and corrects the direction of conflicting reconstruction gradients. It further adjusts gradient scales and adaptively weights the two tasks to coordinate shared-parameter updates, thereby preventing the reconstruction task from harming the final target recognition.
\end{itemize}

\subsection{Outlines and Notations}
The remainder of this article is organized as follows. Section~\ref{Section2} establishes the high-range resolution (HRR) models of the extended target and the ISRJ under Dechirp processing, and formulates the joint jamming suppression and target recognition problem. Section~\ref{Section3} presents the proposed periodicity-prior-guided coordinated learning network (PeCoNet). Section~\ref{Section4} evaluates the proposed method on measured and simulated radar data, and Section~\ref{Section5} concludes this article.

In this article, matrices and vectors are denoted by boldface uppercase and lowercase letters, respectively, and scalars and one-dimensional signals by italic letters. $j=\sqrt{-1}$ is the imaginary unit, and $(\cdot)^{T}$ denotes the transpose. $(\cdot)_N$ denotes the modulo-$N$ operation. For a complex-valued signal $x$, $|x|$ denotes its amplitude. $\|\cdot\|_{2}$ is the Euclidean norm, $\odot$ and $\otimes$ denote the elementwise product and the convolution, respectively. $\mathbb{R}$ denotes the real space. The normalized sinc function and the rectangular window function are defined as $\mathrm{sinc}(x)=\sin(\pi x)/(\pi x)$ and $\mathrm{rect}(t/T)=1$ for $|t|\le T/2$ and $0$ otherwise.

\section{Preliminaries}
\label{Section2}
This section first establishes the HRR models of extended targets and ISRJ under the dechirp-based processing flowchart. The distribution characteristics of the target scattering response and the jamming-induced false targets are then analyzed, revealing the physical origin of the periodic structure of ISRJ. Subsequently, a joint learning model integrating jamming suppression and target recognition is established. The potential optimization conflicts between the two tasks are further analyzed to provide a theoretical basis for the recognition-oriented collaborative optimization.
\subsection{Signal modeling of the target}
Assuming that the radar transmits a linear frequency modulation (LFM) signal, which can be denoted as
\begin{equation}
	s_t(t)=\mathrm{rect}\left(\frac{t}{T_p}\right)\exp\left[j\left(2\pi f_c t+\pi \mu t^2\right)\right],
	\label{eq:1}
\end{equation}
where $f_c$ is the radar carrier frequency, $\mu$ is the chirp rate, $T_p$ is the pulse width, and $\mathrm{rect}(\cdot)$ is the rectangular window function. Assuming that the target consists of $K$ scattering centers, within the $m$th pulse corresponding to slow time $t_m$, the received echo can be expressed as the coherent superposition of the responses of all scattering centers:
\begin{equation}
	s_r(t,t_m)=\sum_{k=1}^{K} A_k\, s_t\left(t-\tau_k(t_m)\right),
	\label{eq:2}
\end{equation}
where $A_k$ is the reflection coefficient of the $k$-th scattering center, $\tau_k(t_m)=\frac{2R_k(t_m)}{c}$ is the corresponding time delay, $c$ is the speed of light, and $R_k(t_m)$ is the range between the radar and the $k$-th scattering center.

To extract the range distribution information of the target, the reference signal with range $R_{\text{ref}}(t_m)$ is used for Dechirp processing. Assuming that the target motion within a single pulse is negligible, the difference-frequency signal after conjugate mixing and low-pass filtering is given by
\begin{equation}
	\begin{gathered}
		s_{i}(t, t_m) = {} \sum_{k=1}^{K} A_k\, \mathrm{rect}\!\left(\frac{t-\Delta\tau_k(t_m)}{T_p}\right) \\
		\times \exp\left\{-j 2\pi\left[\left(f_c+\mu t\right)\Delta\tau_k(t_m)-\frac{1}{2}\mu \Delta\tau_k^2(t_m)\right]\right\}.
	\end{gathered}
	\label{eq:3}
\end{equation}
where $\Delta\tau_k(t_m) = 2(R_k(t_m)-R_{\text{ref}}(t_m))/{c}$.
By applying the Fourier transform to the above difference-frequency signal along the fast-time dimension and neglecting the effects of the residual video phase (RVP) and range walk, the HRR model of the extended target is obtained as
\begin{equation}
	\begin{split}
		h_t(f, t_m) &= {} \sum_{k=1}^{K} A_k T_p\, \mathrm{sinc}\!\left[T_p\left(f+\mu\Delta\tau_k(t_m) \right)\right] \\
		& \times \exp\left\{-j{2\pi f_c}\Delta\tau_k(t_m) \right\},
	\end{split}
	\label{eq:4}
\end{equation}
From \eqref{eq:4}, each target scattering center forms a sinc-shaped response centered at $f_k=-\mu \Delta\tau_k(t_m) $ in the difference-frequency domain. Since the Dechirp frequency is linearly related to the range domain, the frequency-domain envelope reflects the target distribution along the range dimension. For extended targets with a relatively limited number of scattering centers, the HRR signal usually exhibits a certain degree of sparsity. Meanwhile, due to the limited radar bandwidth, the energy of strong scattering centers may spread over adjacent range cells, forming a locally clustered structure.

\subsection{Signal modeling of the ISRJ}
The ISRJ is an active coherent jamming realized by DRFM. The jammer intermittently samples the radar pulse and immediately retransmits the samples after modulation. Depending on the retransmission strategy, ISRJ is mainly categorized into interrupted sampling direct forwarding jamming (ISDFJ), interrupted sampling repetitive forwarding jamming (ISRFJ), and interrupted sampling circular forwarding jamming (ISCFJ). This subsection takes ISDFJ as an example to reveal its periodic structure in the range dimension.

Let the sampling period of the jammer be $T_s$, the sampling duration be $\tau$, and the number of effective samples be $N_c$. The periodic sampling function of finite duration can then be expressed as
\begin{equation}
	p(t)=\sum_{n=0}^{N_c-1} \mathrm{rect}\left(\frac{t-nT_s}{\tau}\right).
	\label{eq:5}
\end{equation}
Neglecting the additional modulation and processing delays and denoting the propagation and forwarding delay of the jamming collectively as $T_j$, the direct forwarding jamming can be modeled as
\begin{equation}
	s_j(t)=\sum_{n=0}^{N_c-1} A_j\, \mathrm{rect}\left(\frac{t-T_j-nT_s}{\tau}\right) s_t(t-T_j),
	\label{eq:6}
\end{equation}
where $A_j$ is the complex amplitude coefficient of the jamming.

Applying the same Dechirp processing as that used for the target echo, the HRR model of ISRJ can be approximated as
\begin{equation}
	\small
	x_j(f_j)\approx \exp(-\phi_j)\cdot \mathrm{sinc}(\tau f_j)\cdot \sum_{n} \mathrm{sinc}\left[N_c T_s\left(f_j-\frac{n}{T_s}\right)\right],
	\label{eq:7}
\end{equation}
where $f_j=f+\mu \Delta T_j$, $\phi_j=-j 2\pi f_c \Delta T_j$, and $\Delta T_j$ is the difference between the jamming delay and the reference delay.
According to the summation term in \eqref{eq:7}, ISRJ appears on the HRR signal as multiple equally spaced sinc-function-weighted peaks. Therefore, the periodic sampling mechanism of ISRJ forms false-target structures with regular spacing in the range dimension, and the interval is determined by the sampling period $T_s$. The duty cycle $\frac{\tau}{T_s}$ mainly affect the amplitude distribution of the false targets of different orders. When the jammer adopts the repetitive forwarding (ISRFJ) or circular forwarding (ISCFJ) strategy, multiple or even grouped false targets are generated within each sampling period, but their fundamental components still recur periodically.

Besides the periodic repetition, the ISDFJ false targets also exhibit an approximate mirror symmetry in the range dimension. According to \eqref{eq:7}, the $\pm n$-th false targets are located at $f_j=\pm n/T_s$ and are weighted by the even-symmetric envelope $\mathrm{sinc}(\tau f_j)$. Their amplitudes are identical, yielding a jamming envelope approximately symmetric about $f_j=0$. In practice, however, this symmetry may be weakened by finite observation, grouped forwarding, or superposition with the target response.

While the target scattering centers exhibit the irregular range distribution, the interrupted sampling mechanism of ISRJ introduces a predictable periodic and symmetric structure in the range dimension. This difference provides a physical basis for extracting the jamming period prior from the mixed echo, and also provides theoretical motivation for the jamming localization and elimination.

\subsection{Problem formulation}W
\label{Section2.C}
In practice, the radar echo is an additive mixture of the target, jamming and noise components. Therefore, the received signal can be expressed as
\begin{equation}
	\bm{h} = \bm{x}_t + \bm{x}_j + \bm{n},
	\label{eq:8}
\end{equation}
where $\bm{x}_t$, $\bm{x}_j$, and $\bm{n}$ denote the discrete target echo, the jamming component, and the additive noise, respectively.
Both the target scattering centers and the ISRJ false targets may form local energy peaks in the range dimension. Optimizing solely according to the signal reconstruction error may suppress the jamming at the cost of weakening the target components that carry discriminative information. Therefore, signal reconstruction error and target recognition performance are not necessarily consistent.

\begin{figure}
	\centerline{\includegraphics[width=19.5pc]{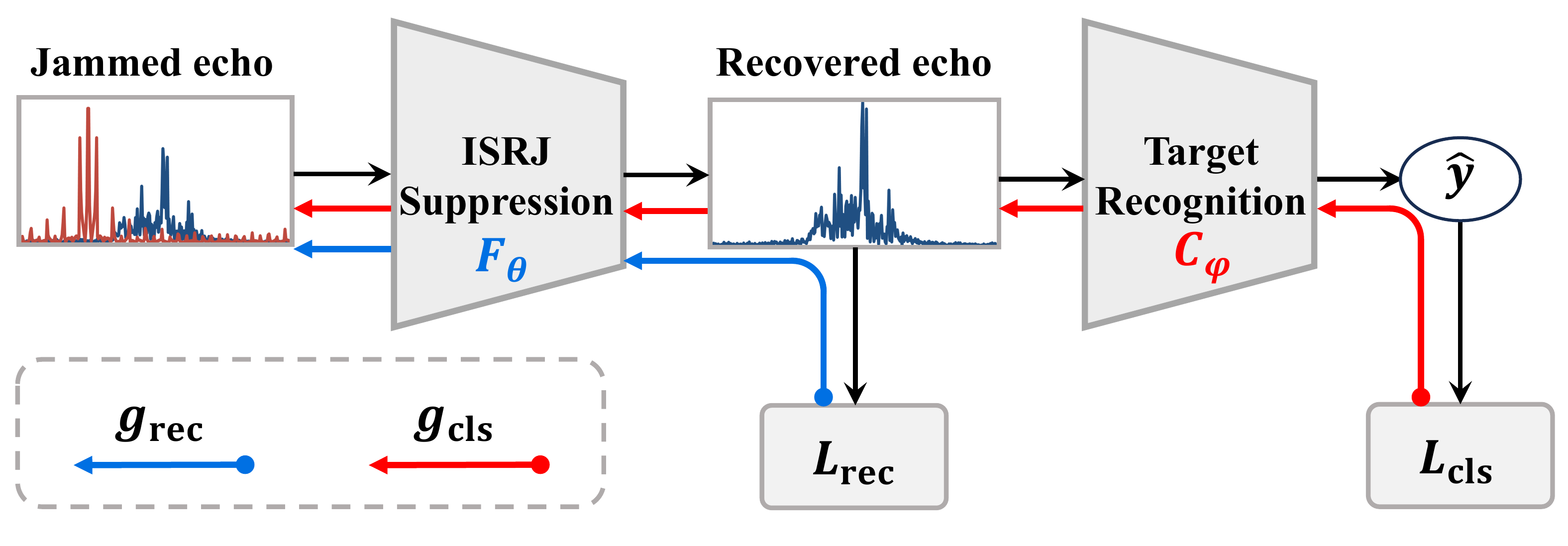}}
	\caption{Workflows of the joint jamming suppression and target recognition framework. The black lines represent data flow, and the red and blue lines represent gradient flow.}
	\label{fig_1}
\end{figure}

To this end, a joint learning framework consisting of a jamming suppression network $F_{\bm{\theta}}$ and a target recognition network $C_{\bm{\varphi}}$ is considered, with the framework shown in Fig. \ref{fig_1}. The jamming suppression task aims to recover the target signal $\hat{\bm{x}}_t = F_{\bm{\theta}}(\bm{h})$ from the mixed observation $\bm{h}$, while the recognition task predicts the target class based on the recovered result. The corresponding optimization objectives are defined as $L_{\mathrm{rec}}$ and $L_{\mathrm{cls}}$.
Although joint training allows the recognition loss to participate in updating the parameters of the reconstruction network, the optimization directions of the two tasks are not always consistent. For the shared parameters $\bm{\theta}$ of the jamming suppression network, the reconstruction and recognition gradients are denoted by $\bm{g}_A$ and $\bm{g}_B$, which yields
\begin{equation}
	\bm{g}_A = \nabla_{\bm{\theta}} L_{\mathrm{rec}}, \quad \bm{g}_B = \nabla_{\bm{\theta}} L_{\mathrm{cls}}.
	\label{eq:10}
\end{equation}

For $\bm{g}_A^{T} \bm{g}_B < 0$, the gradient directions of the two tasks conflict. Consider the update $\bm{\theta}' = \bm{\theta} - \eta \bm{g}_A$ performed solely along the reconstruction gradient. For a sufficiently small step size $\eta$, expanding the recognition loss to first order gives
\begin{equation}
	L_{\mathrm{cls}}(\bm{\theta} - \eta \bm{g}_A)
 	\approx L_{\mathrm{cls}}(\bm{\theta}) - \eta \bm{g}_B^{T} \bm{g}_A > L_{\mathrm{cls}}(\bm{\theta}),
	\label{eq:11}
\end{equation}
According to \eqref{eq:11}, such an update may increase the recognition loss, weakening joint training effectiveness. Therefore, robust anti-jamming target recognition requires not only precise jamming suppression, but also coordinating the optimization of the reconstruction and recognition tasks to preserve target discriminative information during end-to-end training.

\section{Proposed algorithm}
\label{Section3}
\begin{figure*}
	\centerline{\includegraphics[width=38.0pc]{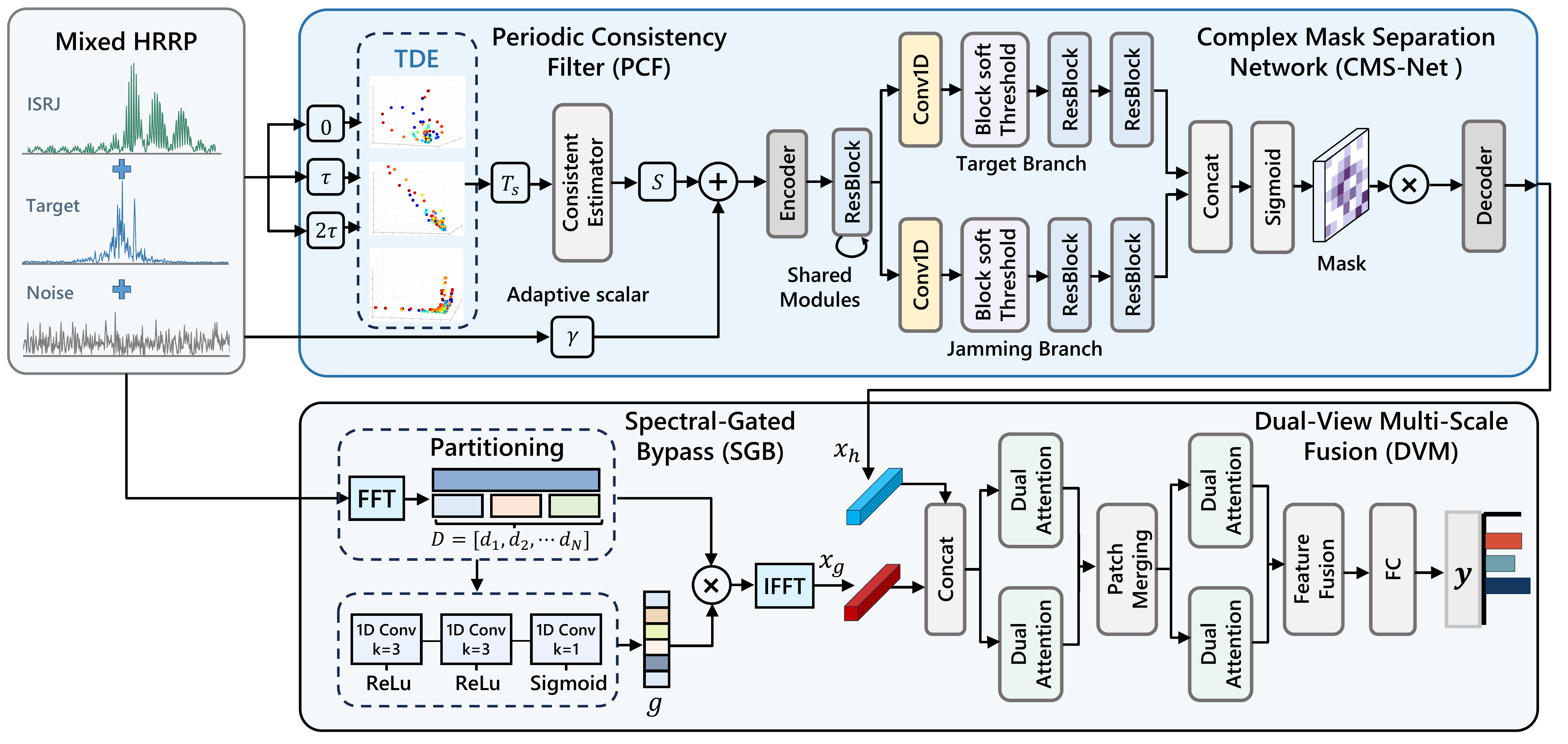}}
	\caption{The overview of the proposed PeCoNet, including the ISRJ suppression part and the target recognition part. The periodic-consistency filter estimates the ISRJ period from the mixed HRRP and localizes the jamming regions, the complex mask separation network separates the residual jamming from the target response, the spectral-gated bypass extracts complementary frequency-domain features from the original observation, and the dual-view multi-scale fusion module fuses the recovered signal with the frequency-domain features for target recognition.}
	\label{fig2}
\end{figure*}

In this paper, we propose a periodicity-prior-guided coordinated learning network for target recognition under ISRJ. By leveraging physical structural priors to guide jamming suppression and recognition-oriented optimization to coordinate task updates, PeCoNet achieves an effective anti-jamming target recognition. As illustrated in Fig. \ref{fig2}, PeCoNet consists of a periodic-consistency filter, a complex-mask separation network, a spectral-gated bypass, and a dual-view multi-scale fusion head. The detailed introduction is as follows. 

\subsection{Periodicity-Prior-Guided Jamming Suppression}
\label{Section3.B}
As described in Section \ref{Section2}, the periodic sampling mechanism of ISRJ produces approximately equally spaced false target peaks in the range domain. To exploit this physical structural prior, a periodic-consistency filter is first designed to estimate the jamming period and construct a location-dependent score, which provides an initial attenuation of the dominant jamming. Guided by this prior, the residual jamming overlapping with the target is then further separated by a complex mask separation network in the feature domain.

\subsubsection{Periodic-consistency filter}
To extract the period of a single-frame mixed echo, the time-delay embedding (TDE) method \cite{takens1981} is adopted to map the one-dimensional echo into a feature space, and estimates the jamming period by measuring the concentration of the embedding vectors toward the diagonal subspace. On this basis, the periodic consistency score is used to softly suppress the potential jamming regions. 

\begin{figure}
	\centerline{\includegraphics[width=18.5pc]{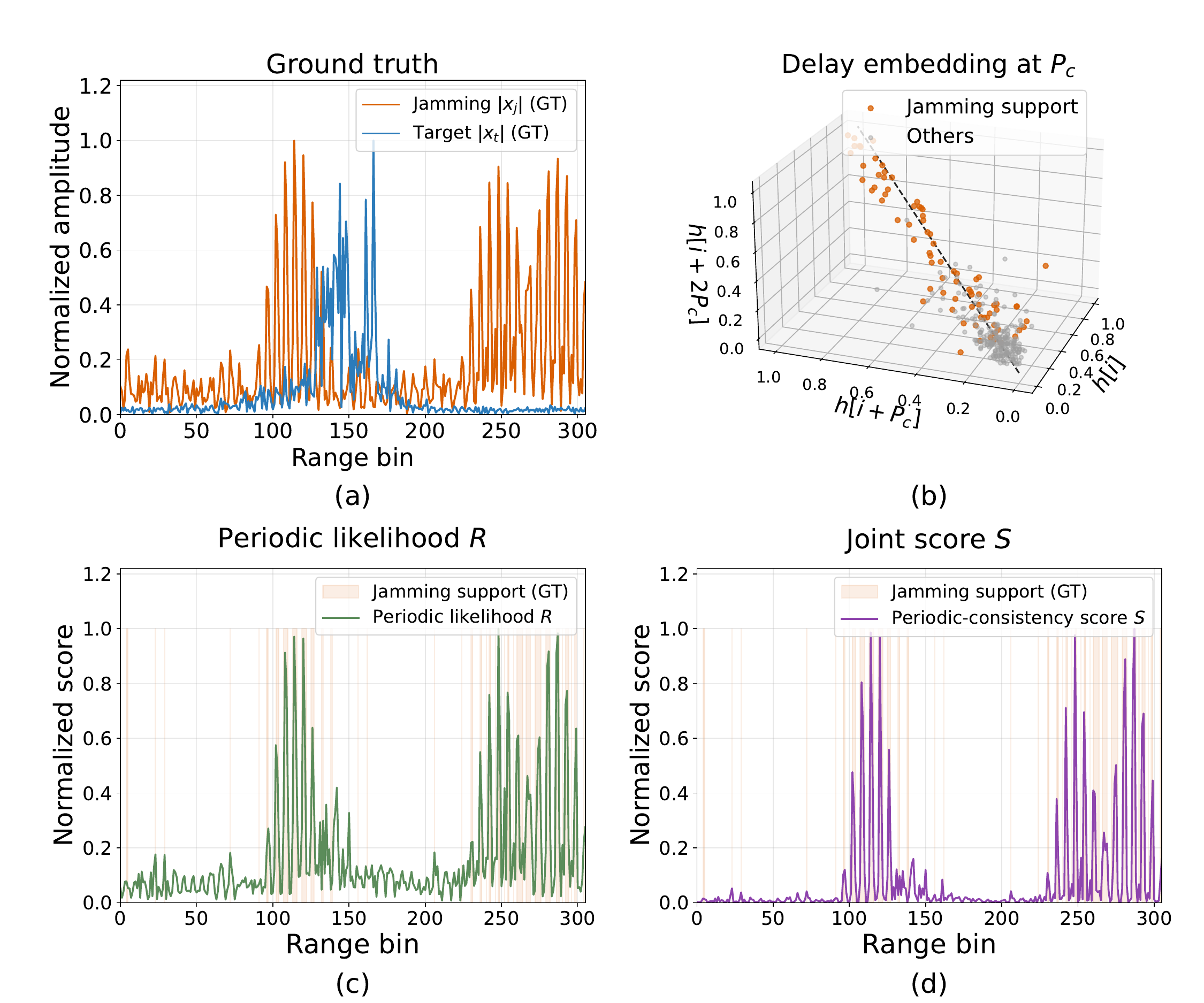}}
	\caption{Workflows of the periodic-consistency filter. (a) The input mixed signal. (b) The delay embedding cloud at the estimated period $P_c$. (c) The periodic likelihood $R$. (d) The periodic-consistency score $S$.}
	\label{fig_2_1}
\end{figure}

For a given input echo $\bm{h}$, the signal is cyclically shifted along the range dimension to construct three topologically equivalent views ($j=0,1,2$), which can be denoted as 
\begin{equation}
	Y_j(i)=\left|\bm{h}\left((i+jp)_N\right)\right|,
	\label{eq:12}
\end{equation}
where $N$ is the number of range cells. $p$ is the candidate period, which covers the typical sampling parameter range of ISRJ. The three views are stacked into a vector $\bm{q}_{p}(i)=\left[Y_0(i), Y_1(i), Y_2(i)\right]^{\top}\in\mathbb{R}^{3}$. If the signal is strictly periodic with period $p$, the feature vectors mainly concentrate along the diagonal direction $\bm{v}=[1,1,1]^{\top}/{\sqrt{3}}$ at the corresponding positions. To facilitate understanding, the workflow of PCF is shown in Fig. \ref{fig_2_1}. As shown in Fig. \ref{fig_2_1}(b), the jamming support undergoes topological collapse in the three-dimensional feature space and degenerates into a one-dimensional subspace. Conversely, if the signal does not possess this period, $\bm{q}_{p}(i)$ will be scattered in the three-dimensional space.

To quantify this topological collapse, the average projection residual of the embedding vectors onto the one-dimensional subspace spanned by $\bm{v}$ is defined as
\begin{equation}
	D(p)=\frac{1}{N}\sum_{i=0}^{N-1}\left\|\left(\mathbf{I}-\bm{v}\bm{v}^{\top}\right)\bm{q}_{p}(i)\right\|_{2}^{2},
	\label{eq:13}
\end{equation}
where $\mathbf{I}$ is the third-order identity matrix. The smaller $D(\tau)$ is, the stronger the amplitude consistency among the three shifted views, and the closer the embedding vectors are to the diagonal subspace. Based on this, a normalized periodic collapse spectrum is constructed as
\begin{equation}
	\hat{D}(p)=1-\frac{D(p)}{\max_{p} D(p)}.
	\label{eq:14}
\end{equation}

The residual $D(p)$ in \eqref{eq:13} thus serves as a computable projection-based surrogate for this diagonal concentration, and $\hat{D}(p)$ reflects the significance of the diagonal topological structure.
On this basis, the estimated jamming period is denoted as
\begin{equation}
	P_c=\arg\max_{p}\hat{D}(p). 
	\label{eq:14_1}
\end{equation}
Then, to map the periodic topological structure back to the one-dimensional range dimension, a three-point min operator is further designed to generate a periodic likelihood, which is given as
\begin{equation}
	R(i)=\min\left(\left|\bm{h}(i)\right|,\ \left|\bm{h}\left((i+P_c)_N\right)\right|,\ \left|\bm{h}\left((i-P_c)_N\right)\right|\right).
	\label{eq:15}
\end{equation}

The genuine jamming slice has energy at $i$ and $i\pm P_c$, while an isolated strong scattering point is empty at $i\pm P_c$. As illustrated in Fig. \ref{fig_2_1}(c), $R(i)$ is suppressed to 0 at isolated strong points, reducing the response of isolated scattering peaks that lack corresponding energy at adjacent periods. Furthermore, by combining it with the amplitude of the current cell, the periodic-consistency score is obtained as
\begin{equation}
	S(i)=\frac{|\bm{h}(i)|\cdot R(i)}{\max_{i}\left[|\bm{h}(i)|\cdot R(i)\right]}.
	\label{eq:16}
\end{equation}

As shown in Fig. \ref{fig_2_1}(d), $\bm{S}=[S(1),...,S(N)]$ characterizes the periodic consistency and the relative jamming intensity of the range cell. 
To ensure the reliability of the prior, a confidence gate is introduced to quantify the presence of structured jamming. This gate is derived directly from the input echo via normalized autocorrelation. Let \(\bm{a}=|\bm{h}|/\max_i|\bm{h}(i)|\) be the peak-normalized amplitude and \(\bar a\) its mean. The normalized autocorrelation is defined as
\begin{equation}
	\mathrm{AC}(\kappa)=\frac{\sum_{i=1}^{L-\kappa} (\bm{a}(i)-\bar{a})(\bm{a}(i+\kappa)-\bar{a})}{\sum_{i=1}^{L} (\bm{a}(i)-\bar{a})^2},
\end{equation}
where $\kappa$ denotes the correlation index.
The physical rationale is that structured ISRJ manifests as a pronounced autocorrelation peak at its repetition period, whereas a clean target decays monotonically and white noise remains aperiodic. We characterize this property using the maximum autocorrelation peak \(\mathrm{ac_p}=\max_{\kappa}\mathrm{AC}(\kappa)\) within the applicable lag range, and formulate the gate as
\begin{equation}
	\gamma(\bm{h})=\mathrm{clip}\!\left(\frac{\mathrm{ac_p}-\theta_0}{\theta_1-\theta_0},0,1\right),
	\label{eq:gamma}
\end{equation}
where \(\theta_0\) and \(\theta_1\) are predetermined thresholds representing the autocorrelation peaks of clean and heavily corrupted echoes, respectively. The gate uses the observed autocorrelation peak as an indication of periodic structure and adjusts the prior-weighting strength on a per-sample basis. Under strong jamming, \(\gamma \to 1\), providing a pre-cleaned signal. Conversely, if the prior estimate becomes unreliable under weak jamming, \(\gamma \to 0\) smoothly reverts the input to the original echo. 
Finally, the original echo is weighted by the periodicity-consistency score, which is given by
\begin{equation}
	\bm{h}_{\mathrm{pf}}=\bm{h}\odot\left(1-\gamma(\bm{h}) \cdot \bm{S}\right).
	\label{eq:17}
\end{equation}

The periodicity prior is incorporated through location-dependent weighting of the mixed echo. The score \(\mathbf S\) determines the spatial distribution of the weighting, while the sample-dependent gate \(\gamma\) controls its overall strength.
This operation adjusts the amplitude of each cell according to the periodic consistency, thereby weakening periodic jamming while preserving target information. 
The reliability of the period estimate is characterized by the following proposition.

\textbf{Proposition 1: } Stability of the period estimate. Let $D_h(p)$ and $D_j(p)$ denote the residual \eqref{eq:13} computed from the mixed echo $\bm{h}$ and the pure jamming $\bm{x}_j$, respectively. Set $\epsilon=\|\bm{x}_t+\bm{n}\|_2/\sqrt{N}$. With this setting, the following bound holds
\begin{equation}
	\sup_{p}\left|\sqrt{D_h(p)}-\sqrt{D_j(p)}\right|\le\sqrt{3}\,\epsilon.
	\label{eq:stability_bound}
\end{equation}
Let $p^{\star}=\arg\min_{p}D_j(p)$ be the unique minimizer of \(D_j(p)\) over the candidate set, and define the margin
\begin{equation}
	g=\min_{p\neq p^{\star}}\left[\sqrt{D_j(p)}-\sqrt{D_j(p^{\star})}\right].
	\label{eq:margin}
\end{equation}
If $g>2\sqrt{3}\,\epsilon$, then $\arg\min_{p}D_h(p)=p^{\star}$, so the estimated period $P_c$ coincides with the true repetition interval. 

The proof is given in Appendix~\ref{app:period_stability}.
Proposition 1 indicates that the period is recoverable whenever the jamming comb is sufficiently distinctive relative to the target and noise perturbation, and it also delineates the failure regime in which the margin becomes comparable to the perturbation level.

\subsubsection{Complex Mask Separation Network}
The periodicity score provides a coarse indication of potential jamming locations, but it may leave residual jamming and weaken target responses. Consequently, the CMS-Net is proposed to refine the weighted representation by modeling jamming-related and target-related features and estimating a feature-domain mask.
Specifically, the encoder first extracts deep features from the prior-weighted representation \(\bm{h}_{\text{pf}}\) via convolution and four shared residual blocks, yielding the latent feature \(\bm{h}^{0}\). Each $\mathrm{ResBlock}$ consists of two convolutions, group normalization (GN), and a skip connection to facilitate gradient flow.

In the jamming branch, \(\bm{h}^{0}\) passes through a convolution, followed by a symmetric convolution and two residual blocks to form the jamming feature \(\bm{f}_j\), which can be expressed as
\begin{equation}
	\bm{f}_j=[\mathrm{ResBlock}]_2\left(\mathrm{SymConv}\left(\mathrm{Conv}\left(\bm{h}^{0}\right)\right)\right).
	\label{eq:20}
\end{equation}
where $\mathrm{Conv}(\cdot)$ denotes the convolution, and the symmetric convolution is defined as
\begin{equation}
	\mathrm{SymConv}(\bm{x})=\frac{1}{2}\left[\mathrm{Conv}(\bm{x})+\mathcal{F}\left(\mathrm{Conv}\left(\mathcal{F}(\bm{x})\right)\right)\right],
	\label{eq:21}
\end{equation}
where \(\mathcal{F}(\cdot)\) denotes the spatial flip along the range dimension. This operator encodes mirror symmetry directly into the network structure, making the jamming branch sensitive to symmetric structural patterns.

In the target branch, to preserve the relatively concentrated scattering responses, \(\bm{h}^{0}\) passes a block soft-thresholding module to suppress insignificant responses, and finally two residual blocks to obtain the target feature \(\bm{f}_t\), which is given by
\begin{equation}
	\bm{f}_t=[\mathrm{ResBlock}]_2\left(\mathrm{BlockST}\left(\mathrm{Conv}\left(\bm{h}^{0}\right)\right)\right),
	\label{eq:22}
\end{equation}
where the block soft-thresholding (BlockST) operation is formulated as
\begin{equation}
	\mathrm{BlockST}(\bm{x})=\bm{x}+\bm{W}_q\,\mathcal{S}_{\lambda}\left(\bm{W}_p\,\bm{x}\right).
	\label{eq:23}
\end{equation}
Here, \(\bm{W}_p,\bm{W}_q\) are learnable weights, and \(\mathcal{S}_{\lambda}(\cdot)\) is the group soft-thresholding operator applied to each feature block \(\bm{z}_b\), which can be denoted as
\begin{equation}
	\mathcal{S}_{\lambda}(\bm{z}_b)=\left(1-\frac{\lambda}{\|\bm{z}_b\|_2}\right)_{+}\bm{z}_b,
	\label{eq:st}
\end{equation}
where \((\cdot)_+=\max(\cdot,0)\) and \(\lambda>0\) is the threshold parameter. The BlockST operation introduces a group-sparsity bias into the target branch, which suppresses low-energy updates while preserving stronger feature blocks. This design favors concentrated target responses without imposing an exact sparsity constraint on the complete feature map.

Finally, the dual-branch features are concatenated along the channel dimension, and a feature-domain complex mask is generated by a convolution and a Sigmoid activation function, which is given by
\begin{equation}
	\bm{M}=\sigma\left(\bm{W}_o\left[\bm{f}_j, \bm{f}_t\right]\right),
	\label{eq:24}
\end{equation}
where \(\bm{W}_o\) is the weight and \(\sigma(\cdot)\) is the Sigmoid activation. The mask element-wise modulates the encoded features, and the decoder convolution then maps the features back to the real and imaginary parts, which can be expressed as
\begin{equation}
	\hat{\bm{x}}_t=\mathrm{Decoder}\left(\bm{F}_e\odot\bm{M}\right).
	\label{eq:25}
\end{equation}

This design combines the preliminary suppression guided by the periodic prior with data-driven feature recovery, providing the recovered target representation for the subsequent dual-view feature fusion and target recognition.

\subsection{Complementary-View Target Recognition}
\subsubsection{Spectral-Gated Bypass}
Although the jamming suppression module in Section \ref{Section3.B} can effectively eliminate ISRJ, this operation may potentially over-suppress weak target scattering centers. To this end, this paper introduces a lightweight spectral-gated bypass from the original echo $\bm{h}$ to extract global features and provide complementary information for the subsequent recognition.

First, the FFT is applied to the original echo to yield its frequency-domain representation \(\bm{X}=\mathrm{FFT}(\bm{h})\). To capture the local spectral structure, the spectrum is uniformly divided into \(L\) frequency blocks. For the \(l\)-th block, a 6-dimensional statistical descriptor is extracted
\begin{equation}
	\begin{aligned}
		\bm{d}_l = \bigl[&\langle |\bm{X}| \rangle_l,\ \max_l |\bm{X}|,\ \langle |\mathrm{Re}\,\bm{X}| \rangle_l,\\
		&\max_l |\mathrm{Re}\,\bm{X}|,\ \langle |\mathrm{Im}\,\bm{X}| \rangle_l,\ \max_l |\mathrm{Im}\,\bm{X}|\bigr],
	\end{aligned}
	\label{eq:26}
\end{equation}
where \(\langle \cdot \rangle_l\) and \(\max_l (\cdot)\) denote the mean and the maximum within the \(l\)-th frequency block, respectively. The descriptors of all \(L\) blocks are stacked as \(\bm{D}=\left[\bm{d}_1,\ldots,\bm{d}_L\right]\in\mathbb{R}^{6\times L}\) and fed into a lightweight convolutional network with a Sigmoid activation to generate per-block attention weights. This weight is then multiplied pointwise back onto the original spectrum
\begin{equation}
	\bm{X}_{\mathrm{gated}}=\bm{X}\odot\sigma\left(\bm{W}_g \bm{D}\right),
	\label{eq:28}
\end{equation}
where \(\bm{W}_g \) denotes the learnable weight. Finally, the inverse FFT is applied to \(\bm{X}_{\mathrm{gated}}\) to obtain the time-domain signal \(\bm{x}_g\). 

\subsubsection{Dual-View Multi-Scale Fusion}
For the two front-end views, \(\hat{\bm{x}}_t\) preserves the recovered target structure, whereas \(\bm{x}_g\) retains the global structural information. To model both views jointly, they are concatenated and enhanced by a dual-attention encoder that applies scale and frequency attention. The encoded feature is then represented at fine (\(k=l\)) and coarse (\(k=h\)) scales, where adjacent range cells are merged by patch merging and a spatial weight is applied to each scale to emphasize informative regions, which is given by
\begin{equation}
	\bm{S}^{k}=\sigma\left(\mathrm{Conv}\left(\bm{F}_k\right)\right),\quad
	\hat{\bm{X}}_k=\frac{\bm{S}^{k}\odot\bm{F}_k}{\|\bm{S}^{k}\odot\bm{F}_k\|_2},\quad k\in\{l,h\},
	\label{eq:30}
\end{equation}
where the division is performed per range cell along the channel dimension. Taking the fine-scale nodes $\hat{\bm{X}}_l$ as queries, a cross-scale association matrix is constructed from the feature similarity between the two scales, which can be denoted as
\begin{equation}
	\tilde{\bm{A}}=\mathrm{softmax}\!\left(\hat{\bm{X}}_l\hat{\bm{X}}_h^{\top}\right),\quad
	\label{eq:31}
\end{equation}
and the aligned coarse-scale feature $\tilde{\bm{X}}_h=\tilde{\bm{A}}\hat{\bm{X}}_h$ is mapped onto the fine-scale node grid. The two scales are then combined by a gated residual, which can be expressed as
\begin{equation}
	\begin{aligned}
		\bm{g}&=\sigma\left(\mathrm{MLP}\left(\left[\hat{\bm{X}}_l;\ \tilde{\bm{X}}_h\right]\right)\right),\\
		\bm{F}_{\text{out}}&=\bm{g}\odot\hat{\bm{X}}_l+(1-\bm{g})\odot\tilde{\bm{X}}_h,
	\end{aligned}
	\label{eq:32}
\end{equation}
Finally, the pooled feature $\bm{F}_{\text{out}}$ is passed through a linear classifier to yield the predicted label.

\subsection{Training mechanism}
The proposed PeCoNet jointly optimizes jamming suppression and target recognition to learn signal reconstruction and class discrimination in a cooperative manner. As aforementioned in Section \ref{Section2.C}, gradient direction conflicts or scale imbalances may arise, causing the reconstruction optimization to affect the recognition performance. To this end, we propose RGA to improve joint training.
The suppression module and the recognition head are optimized by the reconstruction loss and the standard cross-entropy loss, which can be denoted as
\begin{equation}
	L_{\mathrm{rec}}=\left\|\left|\hat{\bm{x}}_t\right|-\left|\bm{x}_t\right|\right\|_{2}^{2}, \quad
	L_{\mathrm{cls}}=\mathrm{CE}\left(\hat{y},y\right),
	\label{eq:loss}
\end{equation}
where \(\bm{x}_t\) and \(y\) denote the ground-truth target echo and class label, respectively.
\begin{algorithm}[t]
	\caption{Recognition-oriented gradient alignment training}
	\label{alg:rga}
	\begin{algorithmic}[1]
		\small
		\setlength{\itemsep}{2pt}
		\setlength{\parsep}{0pt}
		\renewcommand{\baselinestretch}{1}\selectfont
		\REQUIRE Training set $\{(\bm{x}_t,\bm{x}_j,y)\}$, $\beta=0.3$, $K=1$, $T=100$
		\STATE Initialize network parameters $\bm{\theta}$ and $\bm{\varphi}$
		\FOR{$t=1$ to $T$}
		\FOR{each batch}
		\STATE Construct the mixed echo $\bm{h}=\bm{x}_t+\bm{x}_j+\bm{n}$
		\STATE Compute $\bm{S}$ by \eqref{eq:16} and $\gamma(\bm{h})$ by \eqref{eq:gamma}, then $\bm{h}_{\mathrm{pf}}=\bm{h}\odot(1-\gamma(\bm{h})\bm{S})$
		\STATE Forward: $\bm{h}_{\mathrm{pf}}\to\hat{\bm{x}}_t$, $\bm{x}_g=\mathrm{SGB}(\bm{h})$; then $[\hat{\bm{x}}_t,\bm{x}_g]\to\hat{y}$
		\STATE Compute $L_{\mathrm{rec}}$ and $L_{\mathrm{cls}}$
		\STATE $\bm{g}_A\leftarrow\nabla_{\bm{\theta}}L_{\mathrm{rec}}$, $\bm{g}_B\leftarrow\nabla_{\bm{\theta}}L_{\mathrm{cls}}$
		\STATE $\tilde{\bm{g}}_A\leftarrow\bm{g}_A$, $\tilde{\bm{g}}_B\leftarrow\bm{g}_B$, $\hat{\bm{g}}_A\leftarrow\bm{g}_A$
		\IF{$\langle \bm{g}_A,\bm{g}_B\rangle<0$}
		\STATE $\tilde{\bm{g}}_A\leftarrow\bm{g}_A-\frac{\langle\bm{g}_A,\bm{g}_B\rangle}{\|\bm{g}_B\|^{2}}\bm{g}_B$
		\STATE $\tilde{\bm{g}}_B\leftarrow\bm{g}_B-\frac{\langle\bm{g}_A,\bm{g}_B\rangle}{\|\bm{g}_A\|^{2}}\bm{g}_A$
		\STATE $\hat{\bm{g}}_A\leftarrow\tilde{\bm{g}}_A+\beta\|\tilde{\bm{g}}_A\|\bm{u}_B$, $\bm{u}_B=\bm{g}_B/\|\bm{g}_B\|$
		\ENDIF
		\STATE $r=\|\hat{\bm{g}}_A\|/\|\tilde{\bm{g}}_B\|$; rescale $\hat{\bm{g}}_A$ and $\tilde{\bm{g}}_B$ by $\sqrt{\min(r/K,10)}$ in opposite directions
		\STATE $\bm{g}_{\mathrm{total}}=w(t)\hat{\bm{g}}_A+\tilde{\bm{g}}_B$, $w(t)=\bar{L}_{\mathrm{rec}}(t)/\bar{L}_{\mathrm{rec}}(0)$
		\STATE $\bm{\theta}.\mathrm{grad}\leftarrow\bm{g}_{\mathrm{total}}$; $\bm{\varphi}.\mathrm{grad}\leftarrow\nabla_{\bm{\varphi}}L_{\mathrm{cls}}$
		\STATE Update $\bm{\theta}$ and $\bm{\varphi}$ with Adam
		\ENDFOR
		\ENDFOR
		\ENSURE Optimal parameters $\bm{\theta}^*$ and $\bm{\varphi}^*$
	\end{algorithmic}
\end{algorithm}
The reconstruction loss and the recognition loss have different optimization objectives, where the former tends to reduce the error between the recovered signal and the clean reference and the latter drives the network to extract features conducive to class discrimination.
To coordinate the two tasks, the RGA is proposed. Considering that target recognition is the primary task of this paper, the core principle of RGA is to nudge the reconstruction gradient toward the recognition direction. Specifically, the inner product of the reconstruction gradient $\bm{g}_A$ and the recognition gradient $\bm{g}_B$ is computed.
When $\langle \bm{g}_A,\bm{g}_B\rangle<0$, the gradients are mutually projected onto their orthogonal complements, formulated as:
\begin{equation}
	\begin{aligned}
		\tilde{\bm{g}}_A &= \bm{g}_A-\frac{\langle\bm{g}_A,\bm{g}_B\rangle}{\|\bm{g}_B\|^{2}}\,\bm{g}_B,\\
		\tilde{\bm{g}}_B &= \bm{g}_B-\frac{\langle\bm{g}_A,\bm{g}_B\rangle}{\|\bm{g}_A\|^{2}}\,\bm{g}_A,
	\end{aligned}
	\label{eq:proj}
\end{equation}
Since recognition is the primary objective, the reconstruction gradient is then aligned toward the recognition direction as
\begin{equation}
	\hat{\bm{g}}_A=\tilde{\bm{g}}_A+\beta\,\|\tilde{\bm{g}}_A\|\,\bm{u}_B,
	\label{eq:align}
\end{equation}
where $\bm{u}_B=\bm{g}_B/\|\bm{g}_B\|$ is the unit recognition gradient and $\beta$ controls the strength of the correction. As $\tilde{\bm{g}}_A$ is orthogonal to $\bm{g}_B$, \eqref{eq:align} gives
\begin{equation}
	\langle\hat{\bm{g}}_A,\bm{g}_B\rangle=\beta\,\|\tilde{\bm{g}}_A\|\,\|\bm{g}_B\|>0.
	\label{eq:positive}
\end{equation}

The reconstruction gradient not only avoids conflicting with the recognition task but is actively aligned to support it.
After direction alignment, the magnitudes of the two gradients may still be imbalanced. To prevent one task from dominating the optimization, we compute their norm ratio as $r=\frac{\|\hat{\bm{g}}_A\|}{\|\tilde{\bm{g}}_B\|}$. When $r>K$, $\hat{\bm{g}}_A$ and $\tilde{\bm{g}}_B$ are rescaled in opposite directions by a factor of $\sqrt{\min(r/K,10)}$ so that their norms remain at the same order of magnitude. 
For the $t$th epoch, combined with an adaptive weight $w(t)=\frac{\bar{L}_{\mathrm{rec}}(t)}{\bar{L}_{\mathrm{rec}}(0)}$ that decays with the training epochs, the two gradients are merged for parameter update, which is expressed as
\begin{equation}
	\bm{g}_{\mathrm{total}}=w(t)\cdot \hat{\bm{g}}_A+\tilde{\bm{g}}_B.
	\label{eq:36}
\end{equation}

As training proceeds, the reconstruction loss naturally decreases and $w(t)$ gradually diminishes, making the network focus more on the recognition task in the later stage of training. The training procedure is summarized in Algorithm \ref{alg:rga}. At each training iteration, PeCoNet processes the ISRJ-contaminated samples to produce the recovered signal and predicted label, from which $L_{\mathrm{rec}}$ and $L_{\mathrm{cls}}$ are calculated. The RGA strategy then aligns the gradients by resolving the conflicting reconstruction direction and balancing their scales. These gradients are subsequently merged with a decaying weight to update the parameters.

\section{Experiments}
\label{Section4}
In this section, simulated and measured datasets are employed to validate the effectiveness of the proposed approach. An experimental configuration is first established. Then, the experiment section is divided into four parts.
\begin{itemize}
	\item \textit{Performance Comparison:} In this part, anti-jamming target recognition experiments are conducted under a fixed-SJR setting and a multi-SJR setting, respectively. Then, the jamming suppression experiment is conducted to validate the effectiveness of the ISRJ suppresion module.
	\item \textit{Ablation and Mechanism Analysis:} To quantify the contributions of each module,  ablation studies are performed. Furthermore, the periodic prior is evaluated independently via jamming localization and removal analyses.
	\item \textit{Robustness to Unseen Settings:} To evaluate the generalization performance on unseen ISRJ parameters, the model is trained on a restricted parameter range and tested on a strictly disjoint set of samples.
	\item \textit{Measured-Data Validation:} To evaluate the practical performance of the proposed method, target recognition experiments are conducted under real-measured ISRJ.
\end{itemize}

\subsection{Experimental Setup}
\subsubsection{Data description}
\begin{figure}
	\centering
	\includegraphics[width=1.0\linewidth]{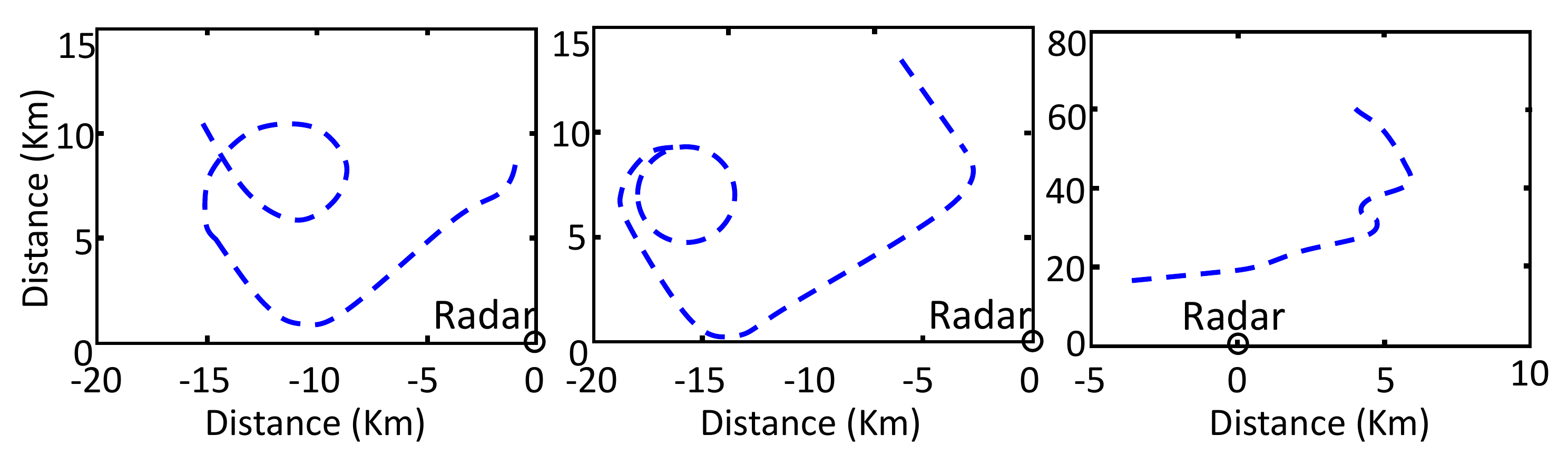}
	\caption{Ground projection of the three target flight paths. (a) An-26,
		(b) Cessna, (c) Yark-42.}
	\label{fig3}
\end{figure}

In this paper, experiments are conducted on a simulated electromagnetic aircraft datasetv\cite{liu2025deep} and a widely used measured dataset \cite{11535586}. 
The simulated dataset contains echoes from six aircraft models generated by three-dimensional electromagnetic modeling. Radar returns are computed from 9.5 to 10.5~GHz at 10-MHz intervals, over azimuth angles of \(0^\circ\)-\(60^\circ\) at \(0.05^\circ\) intervals and elevation angles of \(-15^\circ\)-\(15^\circ\) at \(3^\circ\) intervals. For each aircraft, the resulting data holds dimensions of \(512\times1201\times11\), corresponding to range cells, azimuth angles, and elevation angles. The measured dataset comprises echoes from three aircraft types (Cessna Citation, Yak-42, and An-26), which are acquired by a C-band radar with a center frequency of 5.52~GHz and a bandwidth of 400~MHz. The flight trajectory of each aircraft is shown in Fig. \ref{fig3}. The first recorded echo segment for each aircraft is retained, yielding a dataset of \(3\times306\times26000\) (classes \(\times\) range cells \(\times\) samples per class).

Since the target datasets are constructed under the ISRJ-free environment, the jamming components are formed and injected into the target echoes in a numerically computational approach. 
To match the simulated and measured target datasets, two ISRJ datasets are generated with the same number of samples as their respective target datasets. Each ISRJ dataset contains equal numbers of ISDFJ, ISRFJ, and ISCFJ samples, generated using the parameters in Table~\ref{tab:jamming_parameters_compact}.
Finally, target echoes undergo correlation alignment and \(l_2\) normalization to reduce sensitivity to time shifts and amplitude scaling, and noise is added to the original high-SNR echoes to obtain the prescribed SNR conditions. For each target class, the samples are split into five segments, with the first four used for training and the last reserved for testing. We then randomly shuffle the jamming samples and add them to the target echoes to form the ISRJ-contaminated dataset.
\subsubsection{Parameter settings}
In the proposed network, the CMS-Net consists of eight residual blocks, and all one-dimensional convolutional layers adopt $1\times3$ kernels with 64 channels. The SGB module divides the frequency axis into 18 sub-bands. The DMF module uses an embedding dimension of 64. For the periodic prior, the period search interval is $[6,20]$.
During training, the number of epochs is set to 100, the batch size to 128, and the Adam optimizer is adopted with a learning rate of 0.0003. The gradient alignment coefficient is set to 0.3. All experiments are conducted on an NVIDIA GeForce RTX 4090 GPU.

\subsubsection{Training protocols}
in this part, two training protocols are designed to evaluate the proposed method.
\begin{itemize}
	\item \textbf{Protocol 1 (Fixed-condition training):} The networks are trained exclusively under a fixed anchor condition with \(\mathrm{SNR} = 5\)~dB and \(\mathrm{SJR} = -5\)~dB. 
	\item \textbf{Protocol 2 (Multi-condition training):} The networks are trained on samples that are uniformly sampled from \(\mathrm{SJR} \in [-15, 10]\)~dB and \(\mathrm{SNR} \in [-5, 10]\)~dB.
\end{itemize}

\begin{table}[t]
	\centering
	\caption{ISRJ Parameter Settings}
	\label{tab:jamming_parameters_compact}
	 \begin{tabular}{@{}>{\raggedright\arraybackslash}p{0.0cm}>{\raggedright\arraybackslash}p{1.5cm}>{\centering\arraybackslash}p{1.5cm}>{\centering\arraybackslash}p{1.5cm}>{\centering\arraybackslash}p{1.5cm}@{}}
		\toprule
		& \textbf{Parameter} & \textbf{ISDFJ} & \textbf{ISRFJ} & \textbf{ISCFJ} \\
		\midrule 
		& $\Delta R$ (m) & {$[-45, 45]$} & {$[-45, 45]$} & {$[-45, 45]$} \\
		& $\Delta v$ (m/s) & {$[-10, 10]$} & {$[-10, 10]$} & {$[-10, 10]$} \\
		& $T_s$ ($\mu$s) & $[0.5, 10]$ & $[0.5, 10]$ & $[4, 10]$ \\
		& $\mathrm{duty}$ & $[0.1, 0.8]$ & $[0.2, 0.5]$ & $[0.2, 0.5]$ \\
		& $N_{\text{rep}}$ & $1$ & $[1, 3]$ & $[1, 3]$ \\
		\bottomrule
	\end{tabular}
\end{table}

\subsection{Performance comparison}
\subsubsection{Jamming-resilient target recognition}
\label{Section4.B.1}
To verify the performance of the proposed method, a fixed-condition experiment is first conducted. 
Three single-frame HRRP recognition networks designed for target recognition under jamming conditions are selected as baselines: MSDP-Net \cite{li2025msdp}, FAN \cite{wang2025robust}, and PSF \cite{11536784}. All networks are trained using Protocol 1.
Table \ref{tab:exp1_perf} reports the recognition rates on the two datasets at the anchor condition. The proposed PeCoNet outperforms all compared methods in both cases. Specifically, PeCoNet reaches 93.75\% on the measured dataset, surpassing the second-best MSDP-Net by 3.25\%. The performance gap is even larger on the simulated dataset, where PeCoNet attains 88.50\%, exceeding the second-best approach by 5.30\%.
These gains demonstrate that PeCoNet can effectively improve target recognition accuracy under jamming conditions by explicitly exploiting the ISRJ periodic structure.
\begin{table}[!t]
	\centering
	\caption{Recognition rates (\%) at the fixed anchor condition (SNR = 5 dB, SJR = $-5$ dB) on the measured and simulated datasets.}
	\label{tab:exp1_perf}
	\small
	\begin{tabular}{@{}lcc@{}}
		\toprule
		\multirow{2}{*}{\textbf{Method}} & \multicolumn{2}{c}{\textbf{Dataset}} \\
		\cmidrule(lr){2-3}
		& {\footnotesize\textbf{Measured (3 classes)}} & {\footnotesize\textbf{Simulated (6 classes)}} \\
		\midrule
		MSDP-Net \cite{li2025msdp} & 90.50 & 81.50 \\
		FAN \cite{wang2025robust} & 89.80 & 83.20 \\
		PSF \cite{11536784} & 84.60 & 76.40 \\
		PeCoNet (Ours) & \textbf{93.75} & \textbf{88.50} \\
		\bottomrule
	\end{tabular}
\end{table}

\begin{figure}[t]
	\centerline{\includegraphics[width=20.5pc]{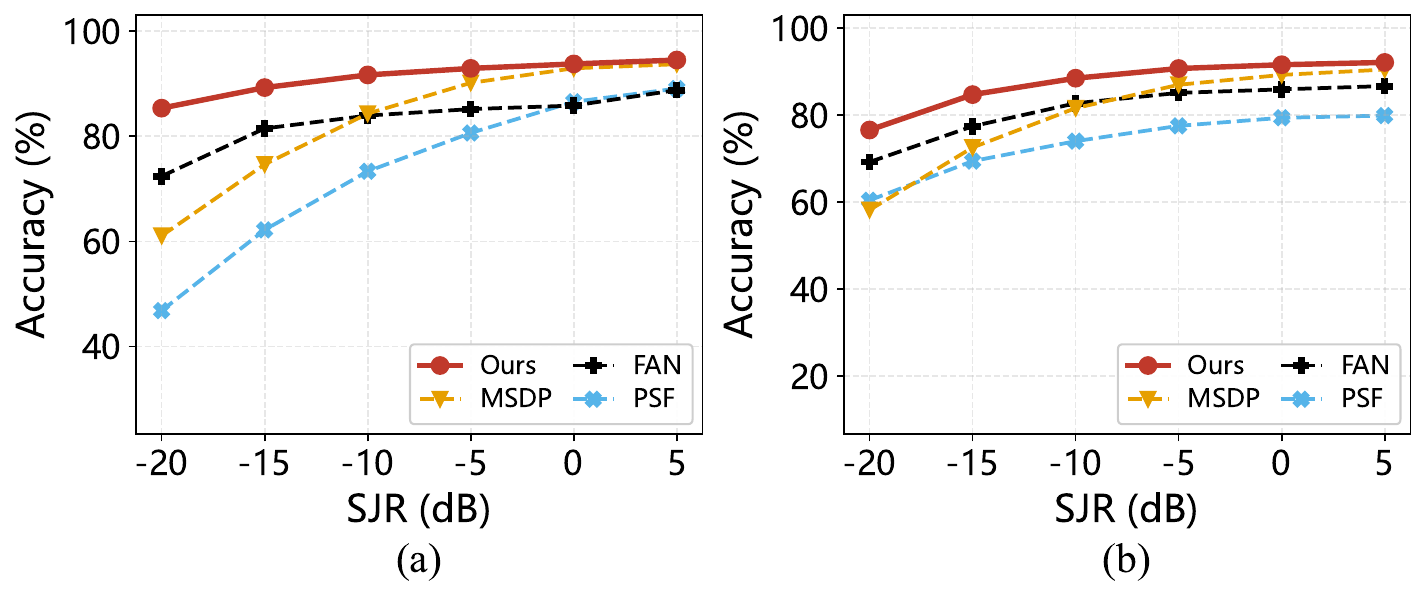}}
	\caption{Recognition accuracy versus SJR of the compared methods. (a) Results on the measured dataset. (b) Results on the simulated dataset.}
	\label{exp2_curves_Sjr}
\end{figure}

\begin{figure}[t]
	\centerline{\includegraphics[width=20.5pc]{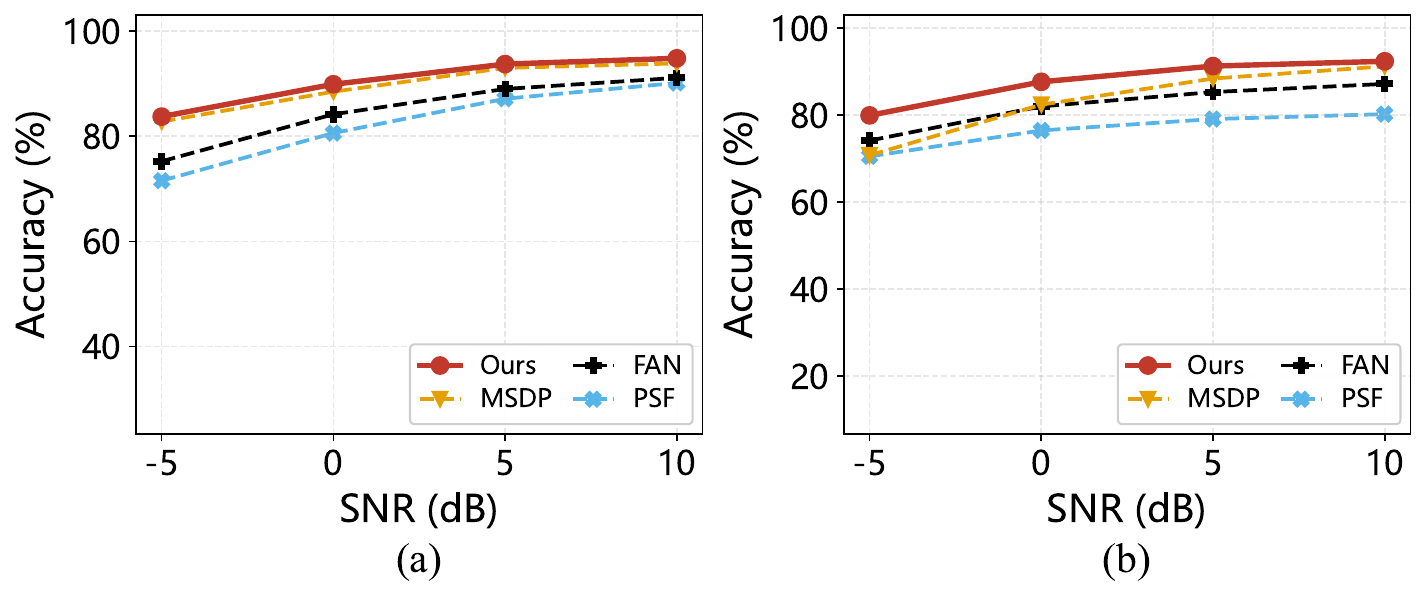}}
	\caption{Recognition accuracy versus SNR of the compared methods. (a) Results on the measured dataset. (b) Results on the simulated dataset.}
	\label{exp2_curves_Snr}
\end{figure}

To evaluate performance under varying conditions, all networks are trained using Protocol 2 and tested across different SNR and SJR settings. The test recognition accuracies of the above four methods are compared in Figs. \ref{exp2_curves_Sjr} and \ref{exp2_curves_Snr}. The proposed PeCoNet achieves the best performance across all scanned conditions, with its advantage expanding significantly as jamming energy increases. On the measured dataset at SJR = -20 dB, the proposed method achieves a recognition rate of 85.3\%, outperforming the second-best FAN by 12.9\%. 
A consistent trend is observed on the simulated dataset, where PeCoNet reaches 76.6\% and leads the second-best method by 7.4\%. 
In terms of SNR, the results on two datasets exhibit notable differences. On the measured dataset, the performance gaps among different methods remain limited in the low-SNR region. However, on the more challenging 6-class dataset, the gaps widen significantly. At SNR = -5 dB, the proposed method maintains 80.0\%, while other methods drop below 74.2\%. 
In summary, the proposed method achieves optimal performance on both measured and simulated datasets under varying jamming intensities and noise levels, with its advantage becoming more pronounced under challenging conditions. This confirms that integrating the ISRJ physical prior with data-driven restoration yields more robust target recognition.

\subsubsection{Jamming suppression}
To further verify the ISRJ suppression performance of the proposed method, jamming suppression experiments are conducted on the measured dataset using Protocol 1. The periodicity-prior-guided jamming suppression module is decoupled from the recognition pipeline and trained exclusively with the reconstruction loss for isolated evaluation. The comparison methods include one traditional method (median filtering) and two deep learning-based methods (ResCU-Net \cite{rs14143445} and DRFN \cite{10234678}, both adapted to the 1-D HRRP form and trained under identical conditions with a reconstruction loss). The correlation coefficient (Corr), peak preservation rate, and amplitude-domain normalized mean square error (NMSE) gain ($\Delta\mathrm{NMSE}$) are adopted to quantify the jamming suppression performance. Corr denotes the correlation coefficient between the output and the reference target echo. The peak preservation rate denotes the proportion of the 15 strongest target scattering peaks with an amplitude deviation below $30\%$, characterizing the preservation of the dominant target scattering structure. $\Delta\mathrm{NMSE}$ quantifies the suppression gain, which can be denoted as
\begin{equation}
	\Delta\mathrm{NMSE}=10\log_{10}\frac{\mathrm{NMSE}(|\bm{x}_m|)}{\mathrm{NMSE}(|\hat{\bm{x}}|)},
\end{equation}
where \(\bm{x}_m\) denotes the input containing jamming, \(\hat{\bm{x}}\) denotes the suppressed output. $\mathrm{NMSE}$ is defined as
\begin{equation}
	\mathrm{NMSE}(\bm{x})=\frac{\|\bm{x}-\bm{x}_{\mathrm{ref}}\|^2}{\|\bm{x}_{\mathrm{ref}}\|^2},
\end{equation}
where \(\bm{x}_{\mathrm{ref}}\) denotes the ground-truth target signal.

\begin{table*}[!t]
	\centering
	\caption{ISRJ suppression performance of the different methods on the measured dataset at the anchor condition (SNR = 5~dB, SJR = $-5$~dB) and at a strong-jamming condition (SNR = 10~dB, SJR = $-20$~dB).}
	\label{tab:dsnr_sjr_3class}
	\begin{tabular}{@{}lcccccc@{}}
		\toprule
		\multirow{2}{*}{\textbf{Method}} & \multicolumn{2}{c}{\textbf{$\Delta$NMSE (dB)} \(\uparrow\)} & \multicolumn{2}{c}{\textbf{Corr} \(\uparrow\)} & \multicolumn{2}{c}{\textbf{Peak preservation rate} \(\uparrow\)} \\
		\cmidrule(lr){2-3} \cmidrule(lr){4-5} \cmidrule(lr){6-7}
		& \textbf{Anchor} & \textbf{SJR = $-20$~dB} & \textbf{Anchor} & \textbf{SJR = $-20$~dB} & \textbf{Anchor} & \textbf{SJR = $-20$~dB} \\
		\midrule
		Median filtering & 6.38 & 9.55 & 0.248 & 0.037 & 0.556 & 0.472 \\
		DRFN \cite{10234678} & 11.13 & 17.22 & 0.820 & 0.023 & 0.787 & 0.563 \\
		ResCU-Net \cite{rs14143445} & 17.99 & 18.78 & 0.946 & 0.041 & 0.862 & 0.577 \\
		PeCoNet (Ours) & \textbf{18.53} & \textbf{22.80} & \textbf{0.949} & \textbf{0.533} & \textbf{0.880} & \textbf{0.642} \\
		\bottomrule
	\end{tabular}
\end{table*}

The jamming suppression results under the anchor condition (SNR = 5~dB, SJR = $-5$~dB) and the strong-jamming condition (SNR = 10~dB, SJR = $-20$~dB) are summarized in Table~\ref{tab:dsnr_sjr_3class}. Under the anchor condition, the proposed module attains the best performance. As the jamming intensity increases, this advantage becomes more pronounced, where the $\Delta$NMSE gain exceeds that of the strongest baseline by 4.02~dB at SJR = $-20$~dB. This demonstrates the stronger robustness of the proposed module against severe jamming. More importantly, a high gain does not necessarily imply faithful recovery of the target HRRP. At SJR = $-20$~dB, the correlation coefficients for both ResCU-Net and DRFN degrade markedly, whereas the proposed module maintains Corr = 0.533 and recovers 64.2\% of the strongest scattering peaks. These results indicate that the baseline networks primarily suppress jamming energy but distort the target waveform, whereas the proposed module removes jamming while preserving the target structure. Median filtering achieves a certain \(\Delta\mathrm{NMSE}\) under strong jamming but severely degrades the target structure. In summary, the proposed method achieves superior jamming suppression and higher target structural fidelity, and this advantage becomes more pronounced as the jamming intensity increases.

\begin{figure}[t]
	\centerline{\includegraphics[width=20.5pc]{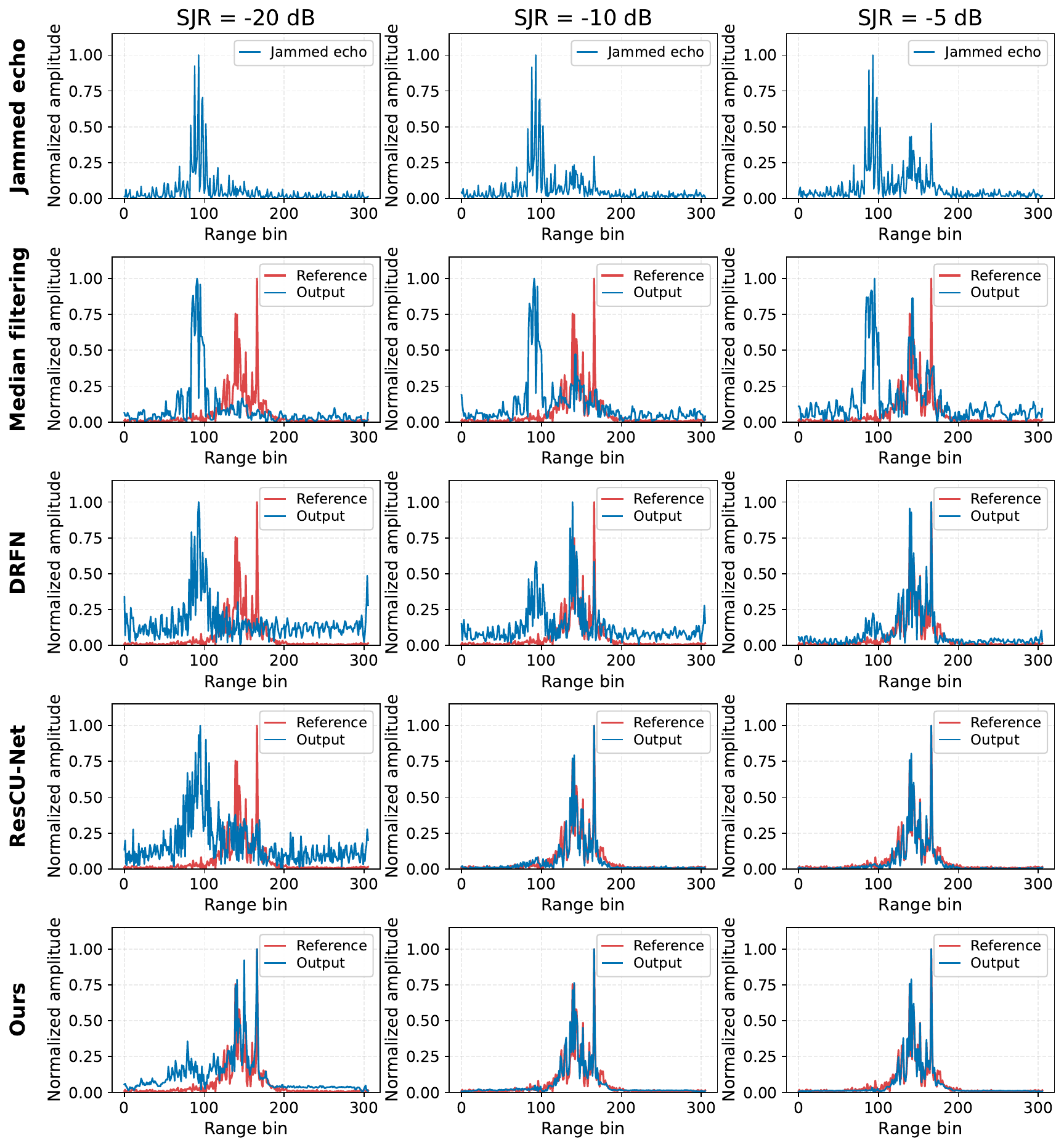}}
	\caption{Suppressed outputs of the compared methods at SJR = $-20$, $-10$, and $-5$~dB (SNR = 10~dB), compared with the reference target signal (red).}
	\label{sjr_outputs}
\end{figure}

Meanwhile, to visualize the jamming suppression performance, the outputs of the compared methods at SJR = $-20$, $-10$, and $-5$~dB (SNR = 10~dB) are compared with the reference target signal, as shown in Fig.~\ref{sjr_outputs}. At SJR = $-20$~dB, the outputs of the conventional methods still contain large residual periodic jamming. Although ResCU-Net partially recovers the main target structure, its peak amplitudes exhibit noticeable deviations, and the DRFN output contains considerable residual false peaks. In contrast, the proposed method maintains high fidelity for both strong and weak scattering centers, with the periodic jamming components effectively removed.
Under weaker jamming conditions (SJR = $-10$ and $-5$~dB), the reconstruction quality of all methods improves. Nevertheless, the proposed approach consistently yields the highest similarity to the reference signal.
\begin{table}[!t]
	\centering
	\caption{Ablation results on the measured dataset under Protocol 2. The anchor condition is SNR $=5$~dB and SJR $=-5$~dB. The strong-jamming condition is SNR $=10$~dB and SJR $=-20$~dB; $\Delta$NMSE is measured at the anchor condition.}
	\label{tab:ablation_components}
	\begin{tabular}{@{}lccc@{}}
		\toprule
		\multirow{2}{*}{\textbf{Variant}} & \multicolumn{2}{c}{\textbf{Recognition accuracy (\%)}} & \multirow{2}{*}{\textbf{$\Delta$NMSE (dB)}} \\
		\cmidrule(lr){2-3}
		& \textbf{Anchor} & \textbf{SJR $=-20$~dB} & \\
		\midrule
		w/o SGB     & 86.82 & 60.87 & 11.94 \\
		w/o CMS-Net & 88.06 & 78.08 & 3.71 \\
		w/o PCF     & 91.04 & 83.84 & 12.51 \\
		w/o RGA     & 90.99 & 81.02 & 4.29 \\
		\midrule
		Full model (PCGrad) & 91.97 & 82.56 & 11.26 \\
		Full model (RGA) & \textbf{92.09} & \textbf{85.63} & \textbf{14.21} \\
		\bottomrule
	\end{tabular}
\end{table}
\begin{figure}[t]
	\centerline{\includegraphics[width=20.5pc]{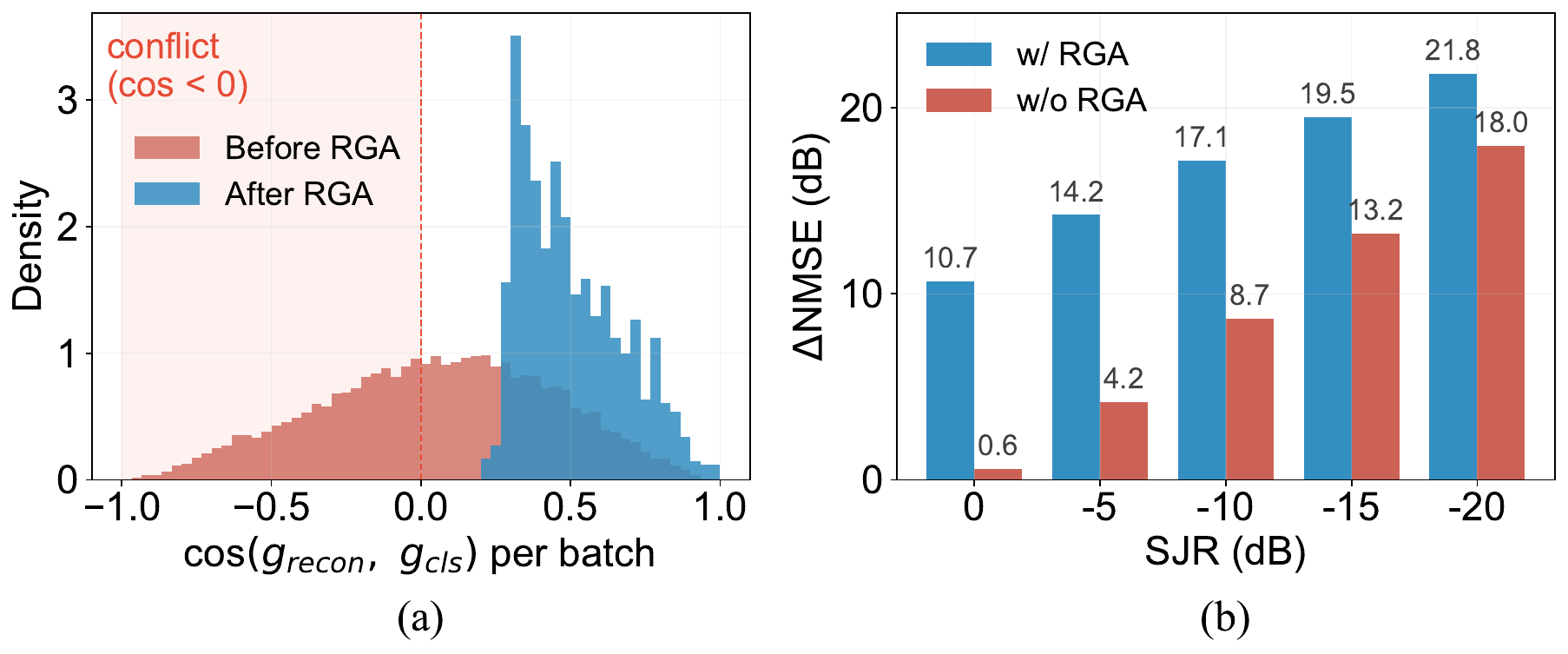}}
	\caption{Gradient conflict and its effect on suppression. (a) Cosine similarity between the reconstruction and recognition gradients before and after RGA. (b) Suppression gain under different SJR with and without RGA.}
	\label{gradient_conflict_before_after}
\end{figure}
\subsection{Ablation and mechanism analysis}
\label{sec:ISRJ-Filter}
To verify the contribution of each module, an ablation study is first conducted in this subsection. The ablation study takes the proposed method as the baseline. Each component is removed individually, and the variants are retrained on the measured dataset under Protocol 2 with all other configurations unchanged. The ablated components include the periodic-consistency filter, the complex mask suppression network, the spectral-gated bypass, and the recognition-oriented gradient alignment. Recognition accuracy is reported at the anchor condition and at a strong-jamming condition (SNR $=10$~dB, SJR $=-20$~dB), and the suppression fidelity is measured by the anchor $\Delta$NMSE.
The ablation results are shown in Table~\ref{tab:ablation_components}. Evidently, the spectral-gated bypass is the primary source of the recognition robustness. Without this module, the anchor accuracy drops by 5.27\% and and the accuracy under strong jamming falls from 85.63\% to 60.87\%. This confirms that the bypass provides an independent feature pathway for the recognition head, compensating for imperfect suppression. Furthermore, the JAMMING suppression capability relies heavily on both the complex mask separation network and RGA. Disabling the CMS-Net reduces the anchor $\Delta$NMSE from 14.2~dB to 3.7~dB, and removing RGA leads to a 9.9~dB $\Delta$NMSE drop. 
\begin{figure*}
	\centerline{\includegraphics[width=41.0pc]{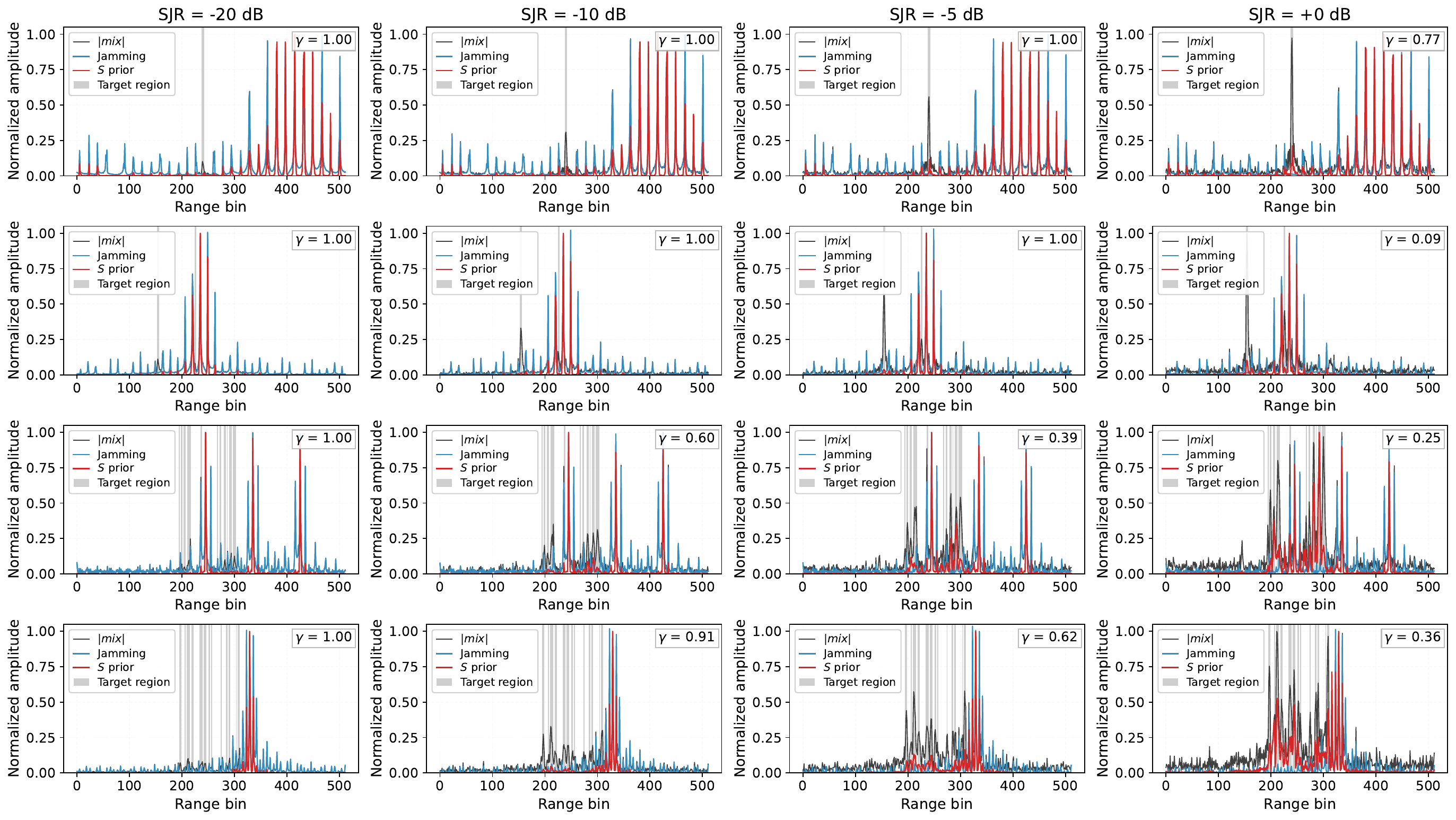}}
	\caption{Comparison of the prior-weighted signal $\mathbf{h}_{\mathrm{pf}}$ with the original mixed signal at different SJR values.}
	\label{fig_mix_S_xpf}
\end{figure*}

To further validate the effectiveness of the proposed gradient strategy, RGA is replaced with the standard PCGrad \cite{yu2020gradient} baseline. Under the same settings, imposing PCGrad strategy during training substantially mitigates the suppression loss and narrows the strong-jamming gap. However, RGA retains an additional 2.95~dB suppression gain and 3.07\% accuracy improvement under SJR $=-20$~dB. 
Fig.~\ref{gradient_conflict_before_after} validates the task conflict during training. As shown in Fig.~\ref{gradient_conflict_before_after}(a), over the first 12 training epochs (5,844 batches), the cosine similarity between reconstruction and recognition gradients is negative for approximately 40\% of the parameter tensors. This confirms that the two tasks frequently push shared parameters in opposite directions. Applying RGA makes the cosine similarity positive, demonstrating that our alignment rule eliminates this antagonistic component effectively. Furthermore, Fig.~\ref{gradient_conflict_before_after}(b) combines this mechanism to jamming suppression performance. Without gradient handling, the suppression gain collapses by up to 10~dB under the strongest jamming. This demonstrates that RGA effectively maintains a trade-off balance between the two tasks, allowing the network to locate the shared minimum region of the two objective functions.
\begin{figure}[t]
	\centerline{\includegraphics[width=12.5pc]{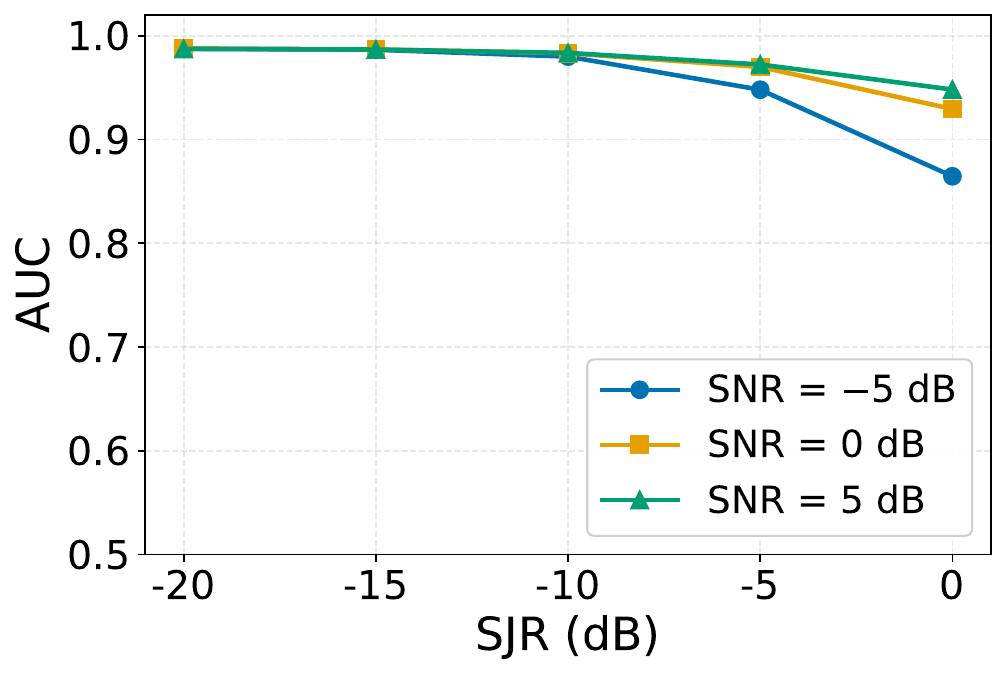}}
	\caption{Localization AUC of the periodic prior $S$ under different SNR and SJR conditions.}
	\label{fig_S_auc_3c_bar}
\end{figure}

Finally, the periodic prior provides a measurable gain. Without the periodic-consistency filter, the anchor recognition accuracy drops by 1.05\% and the suppression gain decreases by 1.7~dB, confirming the importance of periodic-consistency filtering for both tasks.
To visualize the effectiveness of the periodic-consistency filter, the weighted signal $\bm{h}_{\mathrm{pf}}$ extracted by the periodic-consistency filter is shown in Fig. \ref{fig_mix_S_xpf}. At SJR = $-20$~dB ($\gamma = 1.0$), the peaks of $\bm{S}$ are precisely aligned with the periodic jamming comb, and the comb peaks are substantially flattened after weighting, while the isolated target main peak not covered by $\bm{S}$ is fully preserved. As jamming intensity decreases, the accuracy of the prior estimate decreases, and the network automatically reduces $\gamma$ to limit the influence of the prior. Overall, the periodic prior achieves accurate jamming localization and effective elimination under strong jamming, and its strength is adaptively adjusted when the jamming confidence drops.

To quantify jamming localization capability, we adopt the Area Under the Curve (AUC) to measure detection performance in distinguishing jammed from clean regions. Specifically, the estimated periodicity-consistency score $\bm{S}$ represents the detection score, whereas the ground-truth jamming support is the positive class. We calculate the AUC per test sample and report the average.
Fig. \ref{fig_S_auc_3c_bar} shows the localization results across various SNR and SJR settings. Under strong jamming, the prior achieves near-perfect localization accuracy. Moreover, the three SNR lines are nearly identical, indicating that the localization accuracy is robust to the noise level. As the jamming weakens (SJR = $0$~dB), the AUC decreases to 0.87-0.95 and the localization reliability degrades to some extent. However, $\gamma(\bm{h})$ approaches zero in this regime, so the prior is activated only when its localization is reliable, thereby preventing damage to the target under weak jamming.

\subsection{Robustness to Unseen Settings}
\label{sectionC}
\begin{figure}[t]
	\centerline{\includegraphics[width=19.5pc]{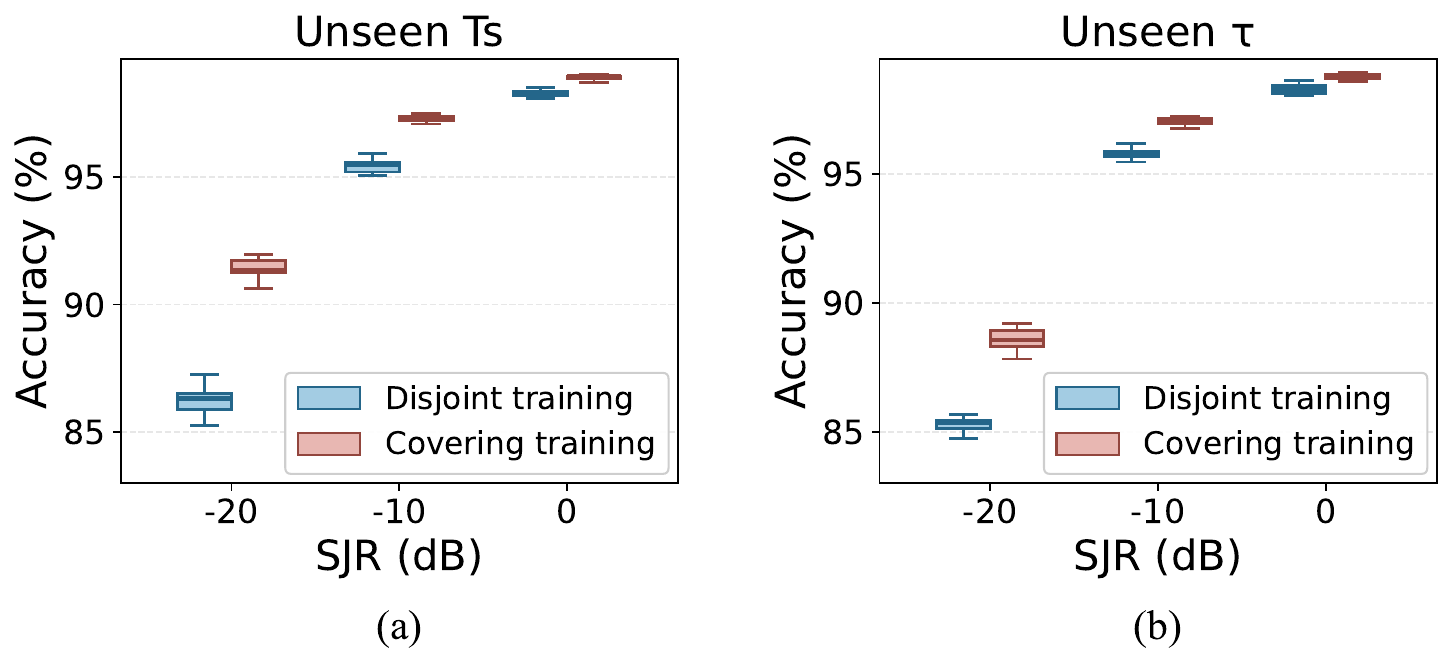}}
	\caption{Recognition accuracy under unseen ISRJ parameters, shown as box plots over 20 independent trials. (a) Testing results under unseen $T_s$. (b) Testing results under unseen duty cycle.}
	\label{violin_Ts}
\end{figure}

To verify the effectiveness of the proposed method in practical scenarios, a parameter sensitivity experiment is conducted. Based on Protocol 2, two separate experiments are conducted to evaluate generalization to unseen ISRJ parameters. In the first experiment, the sampling period is partitioned into disjoint training and test ranges, with $T_s\in[4,6)\cup(8,10]~\mu$s for training and $T_s\in[6,8]~\mu$s for testing. In the second experiment, the duty cycle is partitioned, with $0.2$ and $0.4$ for training and $0.3$ and $0.5$ for testing. 
The proposed method is compared with a reference network that shares the same architecture but is trained with full parameter coverage (in-distribution training). For each condition, 20 independent trials are conducted, with the jamming pairing and noise re-sampled randomly in each trial, and the results are presented as box plots in Fig.~\ref{violin_Ts}.

Under the strict condition that the training and test parameters are completely non-overlapping, the proposed method still maintains high recognition performance. The recognition accuracy for both settings reaches about 98.3\% at SJR = \(0\)~dB, and remains at 85.3\% even under strong jamming at SJR = \(-20\)~dB. The degradation induced by unseen parameters is relatively mild. Specifically, the parameter-covering reference leads by about 5\% in the strong-jamming regime, but the gap converges rapidly as the jamming weakens, amounting to only about 0.5\% at SJR = \(0\)~dB. This indicates that the performance cost of unseen parameters is concentrated in the strong-jamming regime. In addition, the width of the boxes does not exceed 0.5\%, indicating that the above conclusions are highly stable. These observations are consistent with the mechanism of the periodic prior, in which \(\bm{S}\) estimates the jamming period online from the mixed echo rather than relying on parameter values memorized during training, and thus adapts naturally to unseen parameter conditions.

\begin{table}[!t]
	\centering
	\caption{Recognition rates (\%) on the two datasets under measured jamming.}
	\label{tab:real_data}
	\small
	\begin{tabular}{@{}lcc@{}}
		\toprule
		\multirow{2}{*}{\textbf{Method}} & \multicolumn{2}{c}{\textbf{Dataset}} \\
		\cmidrule(lr){2-3}
		& {\footnotesize\textbf{Measured (3 classes)}} & {\footnotesize\textbf{Simulated (6 classes)}} \\
		\midrule
		MSDP-Net \cite{li2025msdp} & 93.68 & 88.08 \\
		FAN \cite{wang2025robust} & 94.12 & 87.31 \\
		PSF \cite{11536784} & 81.50 & 76.33 \\
		PeCoNet (Ours) & \textbf{95.60} & \textbf{90.21} \\
		\bottomrule
	\end{tabular}
\end{table}

\subsection{Measured-data validation}
\label{sectionD}
To further validate the effectiveness of the proposed method in real-world scenarios, we tested the proposed and compared methods using measured ISRJ generated by hardware-in-the-loop simulation. Specifically, after obtaining the measured jamming, they were mixed with the target test signals under the anchor condition (SNR~\(=5\)~dB, SJR~\(=-5\)~dB) to obtain the test samples. Subsequently, the model trained under Protocol 2 (Section~\ref{Section4.B.1}) was used directly, without further training or fine-tuning, on the test samples mixed with measured jamming. As shown in Table~\ref{tab:real_data}, the proposed method achieves recognition accuracies of over 95\% on the 3-class dataset and 90\% on the 6-class dataset, outperforming the other compared methods. Since the waveform details of the measured jamming differ from those of the simulated jamming, the reconstruction accuracy of the CMS-Net is affected. Nevertheless, owing to the integrated multi-condition joint training, the network has been exposed to the full range of conditions from strong to weak jamming during training, and the recognition head has learned to cope with incomplete suppression or partial loss of the target signal. In addition, the spectral gating bypass provides a second feature pathway for recognition that does not depend on suppression quality. Therefore, the recognition method exhibits great robustness even in the presence of suppression residuals.

\section{Conclusion}
\label{Section5}
This article presented PeCoNet, a joint learning framework for radar target recognition under jamming conditions. PeCoNet exploits the periodic structure of ISRJ to guide suppression, injecting a physical prior into data-driven signal recovery. To prevent the loss of discriminative information after suppression, the model fuses the recovered signal with complementary features from the original observation. In addition, RGA strategy is designed to mitigate the potential conflict between jamming suppression and target recognition, thereby improving recognition accuracy during joint training.
Experiments on measured and simulated radar data demonstrate that PeCoNet achieves superior jamming suppression performance and target recognition accuracy, exhibiting reliable performance under unseen jamming conditions.

\appendix[Stability of the Period Estimate]
\label{app:period_stability}
Let $\bm{h}=\bm{x}_t+\bm{x}_j+\bm{n}$, $\bm{\phi}=\bm{x}_t+\bm{n}$, and $\epsilon=\|\bm{\phi}\|_2/\sqrt{N}$. Denote by $a(i)=|h(i)|$ and $a_j(i)=|x_j(i)|$ the amplitudes, and let $\bm{q}_{h,p}(i)$ and $\bm{q}_{j,p}(i)$ be the delay-embedded vectors constructed as in \eqref{eq:12} from $\bm{h}$ and $\bm{x}_j$, respectively. For the projection $P=\mathbf{I}-\bm{v}\bm{v}^{\top}$, the identity
\begin{equation}
	\|P\bm{q}\|_2^2=\tfrac13\left[(q_1-q_2)^2+(q_1-q_3)^2+(q_2-q_3)^2\right]
	\label{eq:proj_identity}
\end{equation}
holds for any $\bm{q}=[q_1,q_2,q_3]^{\top}$. By the reverse triangle inequality, $|a(m)-a_j(m)|\le|\phi(m)|$ for every range cell, hence
\begin{equation}
	\|\bm{q}_{h,p}(i)-\bm{q}_{j,p}(i)\|_2^2
	\le\sum_{k=0}^{2}\left|\phi((i+kp)_N)\right|^2.
	\label{eq:embedding_perturb}
\end{equation}
Since $P$ is non-expansive, and since $\sqrt{D_h(p)}=\frac{1}{\sqrt N}\|(u_h(i))_{i=0}^{N-1}\|_2$ with $u_h(i)=\|P\bm{q}_{h,p}(i)\|_2$ and $u_j(i)=\|P\bm{q}_{j,p}(i)\|_2$, the reverse triangle inequality in $\mathbb{R}^N$ gives
\begin{equation}
	\left|\sqrt{D_h(p)}-\sqrt{D_j(p)}\right|
	\le\frac{1}{\sqrt N}\sqrt{\sum_{i=0}^{N-1}\|\bm{q}_{h,p}(i)-\bm{q}_{j,p}(i)\|_2^2}.
	\label{eq:rms_bound}
\end{equation}
Because $i\mapsto(i+kp)_N$ is a cyclic shift and thus a bijection, $\sum_{i=0}^{N-1}\left|\phi((i+kp)_N)\right|^2=\|\bm{\phi}\|_2^2$. Summing \eqref{eq:embedding_perturb} over $i$ and substituting into \eqref{eq:rms_bound} yields $\left|\sqrt{D_h(p)}-\sqrt{D_j(p)}\right|\le\sqrt{3}\,\epsilon$ for every candidate period $p$, which establishes \eqref{eq:stability_bound}. For $p\neq p^{\star}$, with $g$ defined in \eqref{eq:margin},
\begin{equation}
	\begin{split}
		\sqrt{D_h(p)}-\sqrt{D_h(p^{\star})}
		&\ge\left[\sqrt{D_j(p)}-\sqrt{D_j(p^{\star})}\right]-2\sqrt{3}\,\epsilon\\
		&\ge g-2\sqrt{3}\,\epsilon>0,
	\end{split}
	\label{eq:margin_proof}
\end{equation}
so $p^{\star}$ uniquely minimizes $D_h$. Since $\max_p D_h(p)$ is independent of $p$, $\arg\max_p\hat{D}(p)=\arg\min_p D_h(p)$, and therefore $P_c=p^{\star}$.

\bibliographystyle{IEEEtran} 
\bibliography{ATRNet}

\end{document}